\documentclass[journal]{IEEEtran}

\usepackage{cite}
\usepackage{graphicx}
\graphicspath{{newfig/}}
\usepackage{amsmath,amssymb,amsfonts}
\usepackage{bm}
\usepackage{mathtools}
\usepackage{url}
\usepackage{multirow}
\usepackage{booktabs}
\usepackage{siunitx}
\usepackage{subcaption}
\usepackage{algorithm}
\usepackage{algpseudocode}
\usepackage{tikz}
\usetikzlibrary{arrows.meta, positioning, shapes, fit, calc}
\usepackage{graphicx}

\newcommand{\headcellbox}[2]{%
  \raisebox{-0.6ex}[3.0ex][3.0ex]{%
    \parbox[c][2.6\baselineskip][c]{#1}{\centering\strut #2\strut}%
  }%
}
\begin{document}

\title{HyperRT: An End-to-End Ray Tracing and Physics--AI Integrated Radio Channel Digital Twin Framework for 6G and Beyond}

\author{Ke~Guan,~\IEEEmembership{Senior Member,~IEEE,}
        Ting~Liu,~\IEEEmembership{Graduate Student Member,~IEEE,}
        Danping~He,~\IEEEmembership{Senior Member,~IEEE,}
        Lei Yang,~\IEEEmembership{Graduate Student Member,~IEEE,}
        Guan Gui,~\IEEEmembership{Fellow,~IEEE,}\\
        Zhangdui Zhong,~\IEEEmembership{Fellow,~IEEE,}
        and~Thomas~K\"urner,~\IEEEmembership{Fellow,~IEEE}
        
\thanks{
This work is supported by NSFC under Grant 62371033, Beijing Natural Science Foundation (L253022), S\&T Program of Xiongan New Area XA202501101007K.
\textit{(Corresponding author: Danping He)}

Ke Guan, Ting Liu, and Lei Yang are with the School of Electronic and Information Engineering, Beijing Jiaotong University, Beijing 100044, China (e-mail: kguan@bjtu.edu.cn; tingliu9@bjtu.edu.cn; leiyang@bjtu.edu.cn)

Danping He is with the School of Information and Electronics, Beijing Institute of Technology, Beijing 100081, China. (e-mail: danping.he@bit.edu.cn)

Guan Gui is with the College of Telecommunications and Information Engineering, Nanjing University of Posts and Telecommunications, Nanjing, China. (e-mail: guiguan@njupt.edu.cn)

Zhangdui Zhong is with the School of Electronic and Information Engineering, Beijing Jiaotong University, Beijing 100044, China. (e-mail: zhdzhong@bjtu.edu.cn)

Thomas K\"urner is with the Institute for Communications Technology, Technische Universit\"at Braunschweig, Germany (e-mail: t.kuerner@tu-braunschweig.de)
}
}

\markboth{IEEE Communications Surveys \& Tutorials}%
{Guan \MakeLowercase{\textit{et al.}}: HyperRT: An End-to-End Ray Tracing and Physics--AI Integrated Radio Channel Digital Twin Framework for 6G and Beyond}

\maketitle

\begin{abstract}
Wireless systems are moving toward tightly integrated communication, sensing, and intelligence, requiring radio propagation models that can be continuously aligned with the propagation environment and used directly by autonomous network operations. This trend has stimulated growing interest in radio channel digital twins (RCDTs), which extend wireless channel modeling by maintaining an online channel representation that links the propagation environment, operational nodes, and channel responses. In this context, ray tracing (RT) offers strong physical interpretability along with site specificity, yet its effective use in operational RCDTs remains limited owing to insufficient reconstruction of the propagation environment, inaccurate material electromagnetic (EM) properties, and inadequate support for continuous operational refresh.
Motivated by these limitations, this tutorial presents HyperRT, an end-to-end RT and physics--artificial intelligence (AI) integrated framework that connects geospatial-electromagnetic (Geo-EM) inputs to channel representation spanning amplitude, phase, delay, frequency, spatial, and polarization dimensions. To achieve this, HyperRT is organized around four core modules: (i) Geo-EM Mapping Intelligence (GEMI) for automated Geo-EM model reconstruction customized for propagation modeling, (ii) Physics-constrained Retrieval and Intelligent Scalable Modeling of Material Electromagnetics (PRISM) for realistic material EM-property acquisition, (iii) Base-station (BS) and Emitter Alignment, Calibration, and Operational Node estimation (BEACON) for measurement-driven BS/emitter configuration inference, and (iv) Hybrid Engine for AI-enhanced Ray Tracing (HEART) for highly efficient channel generation through algorithmic acceleration, heterogeneous computing, and AI-assisted learning. In representative operational cases, HyperRT can improve the efficiency of site-specific channel generation by orders of magnitude while maintaining fidelity. Finally, this tutorial reviews the open challenges and potential research directions for RCDTs in the sixth-generation of mobile communications (6G) and beyond.

\end{abstract}


\section{Introduction}

With the transition toward sixth-generation of mobile communications (6G) and beyond, wireless systems are moving into a new operational regime characterized by artificial intelligence (AI)-native radio access networks (RAN) \cite{19,keysight_raysim_2026}, integrated sensing and communication (ISAC) \cite{newref4,65,40}, ultra-massive antenna arrays \cite{antenna2025}, reconfigurable intelligent surface (RIS)-enabled environments\cite{newref21}, and low-altitude three-dimensional (3D) connectivity involving unmanned aerial vehicles (UAVs) \cite{newref27,newref28}, holographic multiple-input multiple-output (MIMO) \cite{newref30}, and cross-band \cite{newref2} operation. These characteristics have collectively elevated the standards for channel representation by the diversity, dynamics, and operational feasibility \cite{newref1,newref32}. Therefore, channel representation becomes a core part of sensing, control, and deployment workflows for 6G and beyond wireless systems.

Wireless channel modeling is foundational for communication system design, evaluation, deployment, and optimization \cite{3Fellow}. Traditional channel models, whether stochastic or deterministic, have successfully supported link- and system-level evaluation \cite{23}, coverage planning \cite{lukas-network}, and performance benchmarking \cite{He2019ComST} across multiple generations of wireless systems. 
However, the aforementioned developments in 6G and beyond impose new requirements on channel modeling, including greater site specificity, tighter integration with antenna behavior, and support for digital twin (DT) and wireless network operations \cite{3Fellow,2,43}.
Collectively, channel models are no longer used solely for offline evaluation; instead, they increasingly serve as structured data backbones for AI training, adaptive optimization, and lifecycle-aware deployment \cite{64,meiwenSR}.

\subsection{From Wireless Channel to Radio Channel, and to Operational RCDT}

Conventional wireless channel modeling primarily focuses on propagation between abstract transmitters (TX) and receivers (RX) and is primarily used for offline analysis and performance evaluation. The shift from ``wireless channel'' to ``radio channel" (RC) reflects a change in perspective from a focus on the physical propagation analysis to communication engineering system design. An RC is typically a systemic concept that incorporates specific hardware characteristics, where the channel observed by operational radio nodes after the propagation channel is conditioned by antenna, RF/front-end, frequency, bandwidth, beam, polarization, and node configuration. Therefore, this tutorial adopts the term radio channel digital twins (RCDTs) to emphasize a broader system context, i.e., digital representations of an RC informed by wave-propagation physics, together with the operational entities on which they depend, such as antenna configurations and network requirements \cite{10,1}. Such a holistic perspective aligns with recent research directions advocating more integrated and system-aware channel representations for 6G and beyond \cite{43,87}. This expanded scope naturally leads to the need for maintaining this representation under changing network conditions. In this tutorial, an \textbf{operational RCDT} refers to a DT framework in which its components are updated at application-driven timescales, ensuring that the maintained channel representation remains consistent with practical network operation.

Correspondingly, the following concepts are defined in this tutorial for a better understanding:
\begin{itemize}
    \item \textbf{Propagation environment}: The propagation environment through which radio waves propagate, comprising structures such as buildings, roads, and trees, as well as terrain.
    \item \textbf{Geospatial-electromagnetic (Geo-EM) model}: It refers to the digital representation of the propagation environment, in which the environment is modeled with 3D geometry, materials, and semantics.
    \item \textbf{Deployment scenario}: It further specifies a configuration that applies on top of the Geo-EM model for simulation and propagation analysis, including TX and RX settings, frequency settings, mobile-scatterer configurations (such as vehicles and UAVs), etc.
    \item \textbf{Operational node}: For mathematical derivations, the conventional TX/RX notation is retained, whereas in system-level discussions, we use the term ‘‘operational node’’ (e.g., BS, emitter, and user equipment (UE)) when the operational meaning is important.
\end{itemize}

Based on these definitions, an operational RCDT refers to a DT framework whose components are updated at application-driven timescales so that the maintained RC representation remains consistent with practical network operation. Geometry may be refreshed when the propagation environment changes; material EM properties may be recalibrated when measurements reveal inconsistencies; BS/emitter configurations may be corrected when operational data are incomplete or inaccurate; and multipath channels may be regenerated according to the update requirements of the communication, sensing, or learning task.

\subsection{What “End-to-End” Means Here}

The term end-to-end is used in this tutorial with two complementary meanings.

\paragraph{Enclosed Workflow} 

It describes a complete pipeline that connects Geo-EM data acquisition and model reconstruction, material EM property retrieval, BS/emitter configuration inference, and highly efficient high-fidelity channel generation. 
This perspective emphasizes automation, refreshability, and lifecycle integration throughout the RCDT workflow. However, the involved modules operate on different timescales and therefore do not require a uniform refresh rate: geometry is updated when structural changes are detected, material properties are recalibrated when conditions change, node configurations are aligned when measurements indicate inconsistency, and the multipath propagation channels are regenerated in response to the refresh requirement of the target application. The output of one component becomes the input of the next: the Geo-EM model provides geometry, material, and semantic information; material EM property retrieval improves the physical consistency of propagation interactions; BS/emitter alignment and calibration improve the operational correctness of simulation inputs; and the channel generation engine produces channel representations for communication, sensing, and AI-oriented radio functions.

\paragraph{Whole Radio Channel Formation} 

It also describes the full set of elements involved in RC formation, extending the scope from propagation alone to a transceiver-aware channel representation. The modeling starts with Geo-EM model reconstruction, proceeds through material EM properties retrieval, the BS/emitter configuration inference, and further includes the receiver-side settings. That is, this tutorial considers more realistic factors that may influence the propagation process.
This ensures that the modeling process, or here the DT process, captures the major factors that affect the RC.

\subsection{Why Ray Tracing Matters for Operational RCDTs}

The propagation problem in 6G and beyond is increasingly heterogeneous in frequency, spatial scale, and operating regime. Higher and broader frequency bands, directional and beamformed links, dynamic blockage, mobility, and greater environmental sensitivity make it difficult for channel models to support accuracy, updateability, and operational consistency simultaneously \cite{newref14,newref2,newref7}. Operational RCDTs therefore require channel representations that are physically interpretable, site-specific, and connected with the actual deployment environment.

Channel models have traditionally been used as analytical or simulation methods for evaluating wireless communication performance \cite{3Fellow}. In this context, ray tracing (RT) is important because it provides a physically interpretable and site-specific channel generation engine. By reconstructing multipath propagation via geometric interactions, RT can link environmental geometry, material EM properties, node configurations, and antenna behavior to channel quantities such as path gain, phase, delay, angle, and polarization. Compared with purely statistical abstractions, RT provides a more direct association between the wave-propagation procedure and the environment. Compared with full-wave solvers, including the method of moments (MoM), finite-difference time-domain (FDTD), and finite element method (FEM), RT offers a practical balance between physical fidelity and computational efficiency for large-scale site-specific channel generation.

Nevertheless, RT alone is not sufficient for operational RCDTs. Conventional RT workflows are often designed for offline simulation: the propagation environment is reconstructed in advance, material EM properties are assigned from predefined values, node configurations are assumed to be known, and simulation results are analyzed afterward. Operational RCDTs require a different workflow, where the propagation environment, material EM properties, node configurations, and generated channels must remain aligned with multi-source measurements and network updates. The challenge is therefore not simply to run RT faster, but to embed RT within an RCDT workflow that can sense, reconstruct, calibrate, generate, and refresh RC representations.

\subsection{Architectural Challenges and Contributions Toward Operational RCDTs}

High-performance RT frameworks have improved geometric fidelity and computational throughput, laying an important foundation for site-specific channel generation \cite{new_5}. 
Nevertheless, when RT is used as part of operational RCDTs, four practical challenges become important: (i) Low-altitude 3D mobility and dynamic urban scenes increase the burden on Geo-EM model reconstruction and update; (ii) multi-band and high-frequency operation are sensitive to material EM uncertainty, yet the material EM properties used are often theoretical or library-based values; (iii) sensing-aware radio functions increase the need for accurate node configuration, while BS/emitter-side information, including location and antenna configuration, is often unavailable, outdated, or spatially inaccurate in practical deployments \cite{80}; (iv) computing efficiency is still insufficient to support the various refreshing requirements in different DT systems. These challenges limit RT-based frameworks' ability to serve as continuously updated propagation engines in modern radio workflows.

To address this gap, this tutorial presents HyperRT (https://www.wista.global/hyperrt), a
framework that enables end-to-end RCDT from multi-source measurements to channel generation, integrating the channel modeling into operational radio networks. An earlier conference paper introduced the initial GIS-to-CIR concept
of HyperRT and reported representative computational results \cite{GuanHyperRT2026}. This tutorial substantially extends that work
in scope, depth, and organization. The central challenge addressed in this tutorial is how to maintain propagation-consistent digital representations of radio environments that evolve with the physical world. 
To solve this, this tutorial also answers practical questions that arise when RT is used as an operational RCDT engine: how should the propagation environment be converted into a Geo-EM model? How can material EM properties be retrieved and scaled across different frequency bands? How can BS/emitter configuration be aligned with measurements? How can channel generation remain efficient enough for different DT refresh requirements? These questions motivate the four core modules of HyperRT and determine the structure of the tutorial. The main contributions are summarized as follows.

\begin{itemize}

\item It introduces HyperRT as an end-to-end RCDT framework, clarifying how conventional channel models evolve into automated, maintainable channel engines from multi-source measurements to RC generation within a unified workflow.

\item It systematically organizes the key enabling methods into four core modules: automated Geo-EM model reconstruction, measurement-aligned material EM property retrieval, BS and emitter configuration inference, and efficient-fidelity propagation computation, with the input-output role of each module clearly instructed.

\item It discusses representative case studies and open challenges to illustrate how such workflows can support communication-, sensing-, and learning-oriented radio applications under realistic deployment.

\end{itemize}

The remainder of this tutorial is organized to progressively introduce the concepts, architecture, enabling modules, and applications of RCDTs. Section~\ref{sec:bg} provides RC representation and high-performance RT foundations for RCDTs.  
Section~\ref{sec:framework} then presents the overall HyperRT architecture and describes the end-to-end workflow that connects multi-source measurements and scalable channel generation within an RCDT framework.  
Sections~\ref{sec:gemi} to~\ref{sec:heart} introduce, in detail, four core modules that realize HyperRT. 
Beyond these modules, Section~\ref{sec:output} describes how channel outputs are organized to support communication, sensing, and learning-driven radio functions.
Section~\ref{sec:case} presents representative application deployment scenarios and case studies demonstrating the potential of RCDT-enabled RC engines. 
Section~\ref{sec:openchallenges} outlines open challenges and future research directions toward city-scale operational RCDTs in future wireless networks. Finally, Section XI concludes the tutorial.

\subsection{Acronyms}

To keep the discussion readable across propagation, computer graphics, and AI communities, Table~\ref{tab:acronym} summarizes the principal acronyms used throughout this tutorial. These acronyms follow standard usage in their respective areas and are used consistently after their first appearance.

\begin{table*}[!t]
\centering
\caption{Main Acronyms Used in This Tutorial}
\label{tab:acronym}
\small
\setlength{\tabcolsep}{4pt}
\renewcommand{\arraystretch}{1.05}
\begin{tabular}{p{0.10\textwidth} p{0.32\textwidth} p{0.10\textwidth} p{0.32\textwidth}}
\hline
3D       & Three-Dimensional                                          & 6G        & Sixth Generation of Mobile Communications                  \\
AI       & Artificial Intelligence                                    & AoA       & Angle of Arrival                                            \\
AoD      & Angle of Departure                                         & ARFCN     & Absolute Radio Frequency Channel Number                    \\
BA       & Bundle Adjustment                                          & BEACON    & Base-station and Emitter Alignment, Calibration, and Operational Node estimation \\
BIM      & Building Information Modeling                              & BRDF      & Bidirectional Reflectance Distribution Function            \\
BS       & Base Station                                               & CAD       & Computer-Aided Design                                      \\
CIR      & Channel Impulse Response                                   & CPU       & Central Processing Unit                                    \\
CSI      & Channel State Information                                  & CTF       & Channel Transfer Function                                  \\
DT       & Digital Twin                                               & EIRP      & Equivalent Isotropically Radiated Power                    \\
EM       & Electromagnetic                                            & FDTD      & Finite-Difference Time-Domain                              \\
FEM      & Finite Element Method                                      & GEMI      & Geo-EM Mapping Intelligence                                \\
Geo-EM   & Geospatial-Electromagnetic                                 & GIS       & Geographic Information System                              \\
GNN      & Graph Neural Network                                       & GO        & Geometrical Optics                                         \\
GPU      & Graphics Processing Unit                                   & HEART     & Hybrid Engine for AI-Enhanced Ray Tracing                  \\
HR       & High-Resolution                                            & ISAC      & Integrated Sensing and Communication                       \\
LR       & Low-Resolution                                             & MAP       & Maximum A Posteriori                                       \\
mmWave   & Millimeter-Wave                                            & MoM       & Method of Moments                                          \\
MPC      & Multipath Component                                        & MUSIC     & Multiple Signal Classification                             \\
MVS      & Multi-View Stereo                                          & PCI       & Physical Cell Identity                                     \\
PRISM    & Physics-Constrained Retrieval and Intelligent Scalable Modeling of Material Electromagnetics
                                                                      & QuaDRiGa  & Quasi-Deterministic Radio Channel Generator                \\
RAN      & Radio Access Network                                       & RANSAC    & Random Sample Consensus                                    \\
RCDT     & Radio Channel Digital Twin                                 & RF        & Radio Frequency                                            \\
RGB      & Red, Green, and Blue                                       & RL        & Ray Launching                                              \\
RSRP     & Reference Signal Received Power                            & RSRQ      & Reference Signal Received Quality                          \\
RSSI     & Received Signal Strength Indication                        & RT        & Ray Tracing                                                \\
RX       & Receiver                                                   & SAGE      & Space-Alternating Generalized Expectation-Maximization     \\
SAGIN    & Space--Air--Ground Integrated Networks                     & SBR       & Shooting-and-Bouncing-Ray                                  \\
SCM      & Stochastic Channel Model                                   & SfM       & Structure-From-Motion                                      \\
SIFT     & Scale-Invariant Feature Transform                          & SINR      & Signal-to-Interference-plus-Noise Ratio                    \\
SLAM     & Simultaneous Localization and Mapping                      & SR        & Super-Resolution                                           \\
TA       & Timing Advance                                             & THz       & Terahertz                                                  \\
TX       & Transmitter                                                & UAV       & Unmanned Aerial Vehicle                                    \\
UE       & User Equipment                                             & UTD       & Uniform Theory of Diffraction                              \\
VL       & Visible Light                                              & ZoA       & Zenith Angle of Arrival                                    \\
ZoD      & Zenith Angle of Departure                                  &           &                                                            \\
\hline
\end{tabular}
\end{table*}

\section{Radio Channel Representation and High-Performance RT Foundations for RCDTs}
\label{sec:bg}

This section establishes the theoretical and operational basis for using HyperRT as an RCDT framework. The purpose is to identify the minimum set of representation concepts that a reader must understand before building an end-to-end workflow for converting propagation environment data into RC generation. The discussion therefore follows one practical question: what physical basis can provide site-specific, physically interpretable, and refreshable RC representations for operational RCDTs?

\subsection{From Channel Models to Radio Channel Representation}

For an operational RCDT, a channel model is useful only if it can be connected to the propagation environment, the operational nodes, and the update requirements of the target radio function. It is a system-level representation observed through practical radio equipment, where the RF transmit configuration and transmit antenna, the propagation medium and environment, and the receive antenna jointly determine the final channel available to communication, sensing, and learning functions. Therefore, a channel model used by an operational RCDT should not stop at propagation-path descriptors; it should also support the transformation from propagation mechanisms to antenna-, RF-, beam-, polarization-, and bandwidth-conditioned RC observables. This requirement is stronger than conventional offline channel generation. Specifically, in AI-driven radio workflows, site-specific channel datasets are used to support learning-based antenna parameter optimization, automated RAN configuration, and adaptive network operation \cite{keysight_raysim_2026,altair_winprop, ericsson_softbank_airan_2024}. Similarly, city-scale and high-fidelity channel datasets are increasingly required for CSI compression and AI-assisted physical-layer design across multiple frequency bands \cite{keysight_ai_phy_6g}. These use cases require channel models to serve as upstream data providers for communication, sensing, and learning functions.

\begin{figure}[!t]
\centering
\includegraphics[width=1\columnwidth]{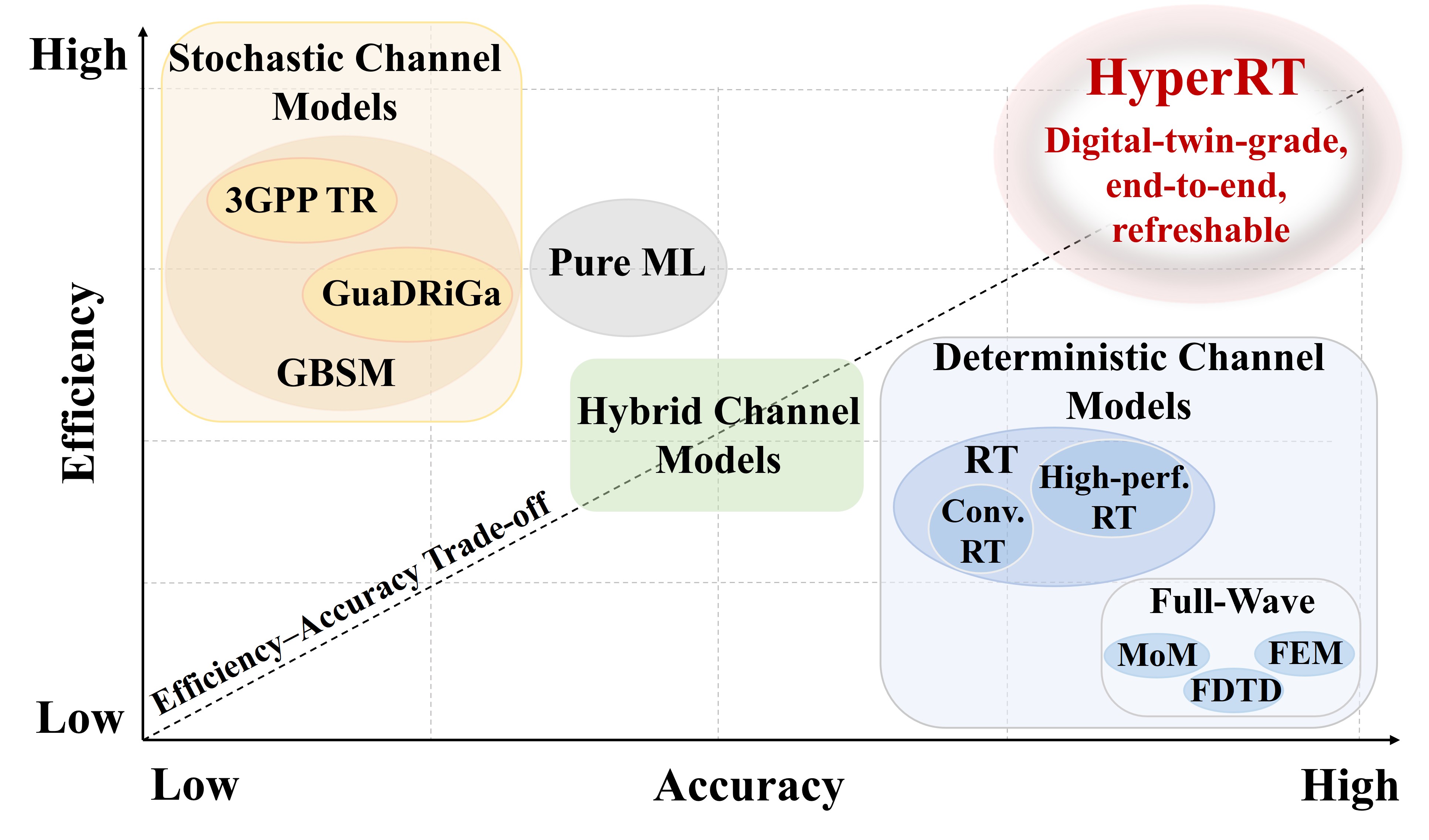}
\caption{Comparison of representative channel modeling approaches in terms of accuracy and computational efficiency.}
\label{fig:models}
\vspace{-0.5cm}
\end{figure}

Fig.~\ref{fig:models} compares representative channel modeling approaches in terms of accuracy and computational efficiency. Stochastic channel models (SCMs), including the 3GPP TR 38.901 model \cite{ETSI_TR_138901_R19}, geometry-based stochastic models (GBSMs) \cite{GBSM}, and QuaDRiGa \cite{QuaDRiGa}, remain efficient tools for standardization, system-level evaluation, and reproducible benchmarking, yet their generated channels are only indirectly associated with environment-specific propagation procedures. Operational RCDTs require a stronger physical link to explain path variations, object blockage, and material-EM effects.

Physics-based methods provide this link at different scales: full-wave solvers such as MoM, FEM, and FDTD offer high-fidelity EM analysis for device-, component-, and small-scene-scale problems, whereas ray-based methods, including RT, ray launching (RL), and shooting-and-bouncing-ray (SBR) \cite{68}, provide better scalability for large scenes. RT first constructs the propagation channel by searching for valid TX--RX propagation paths in the Geo-EM environment, accounting for path loss, delay, AoA/AoD, phase, multipath structure, and object-level interactions. When these propagation paths are further conditioned and updated by realistic BS/emitter configuration, RF transmit settings, antenna pattern, array/beam configuration, polarization, bandwidth, and receive-side antenna characteristics, they become an RC representation suitable for operational RCDTs. RT is therefore well suited to site-specific RC quantities used in MIMO, ISAC, and digital-twin applications, while RL/SBR launch rays or ray tubes and are often used for coverage-oriented calculations. Hybrid and ML-based models further improve efficiency or represent unresolved scatterers \cite{new_8}, \cite{new_9}. In this landscape, HyperRT adopts RT as its physical propagation engine because RT explicitly links the Geo-EM scene, material EM properties, BS/emitter configuration, antenna behavior, and generated channel outputs around this site-specific basis.

\begin{table*}[!t]
\centering
\caption{RT output contents and their roles in RC representation.}
\label{tab:rt_output_representation}
\renewcommand{\arraystretch}{1.18}
\begin{tabular}{p{0.22\textwidth}p{0.35\textwidth}p{0.3\textwidth}}
\hline
\textbf{Output category} & \textbf{Main content} & \textbf{Role in analysis} \\
\hline
Geometry and operational node configuration
& Operational node configuration: BS/emitter positions, orientations, antenna configuration, antenna pattern, sector setting, polarization, carrier frequency, bandwidth, Tx power/EIRP, Rx RF settings, and snapshot index
& Defines the spatial and temporal context of each simulated link, including antenna-coordinate AoA/AoD, polarization response, beam-dependent channel response.\\
\hline
Power and channel response
& Received power, CTF, per-ray CTF, frequency
& Characterizes link quality and frequency-domain response \\
\hline
Multipath structure
& Number of rays, ray types, bounce count
& Describes propagation composition \\
\hline
Path and angular descriptors
& Delay, path distance, path loss, phase, AoA/ZoA, AoD/ZoD
& Supports ray-level and directional channel analysis \\
\hline
Object-level interaction semantics
& Bounce-point coordinates, contacted objects/material
& Supports object-aware analysis, sensing, and localization \\
\hline
Reserved fields
& Block layer, block point
& Reserved for future extension \\
\hline
\end{tabular}
\end{table*}

In this tutorial, the RC representation in an RCDT is defined as a structured, link-specific, and object-associated description of the RC, characterized by multi-dimensional features; see Table~\ref{tab:rt_output_representation}. It contains both link-level channel quantities, such as received power, CTF, per-ray CTF, and frequency-domain response, and the spatial-temporal simulation context, multipath composition, ray-level propagation descriptors, and object-level interaction semantics. The operational node configuration maps the propagation channel into the RC observed by practical radio equipment. Therefore, an RCDT channel representation is more than a numerical channel output; it is a physically traceable representation that records where and when the link is simulated, how the multipath components are formed, which propagation paths contribute to the channel response, and which objects or materials are involved in the wave interactions.

More specifically, the representation first includes the geometry and link configuration, such as TX/RX positions, simulation time, and snapshot index, which define the spatial and temporal context of each simulated link. It then includes power and channel response quantities, including received power, CTF, per-ray CTF, and frequency information, which characterize link quality and frequency-domain behavior. Beyond these link-level quantities, the representation further records the multipath structure, including the number of rays, ray types, and bounce count, so that the propagation composition of the channel can be analyzed. For each ray, path, and angular information, such as delay, path distance, path loss, phase, AoA/ZoA, and AoD/ZoD, provide ray-level and directional information. Finally, object-level interaction semantics, including bounce-point coordinates and the objects or materials contacted, connect the channel response to the propagation environment and support object-aware analysis, sensing, and localization.

With these contents, the channel representation required by an RCDT becomes a bridge between RT computation and digital-twin operation. This structure allows the RCDT to update, compare, diagnose, and reuse channel information when the propagation environment, material EM properties, operational node configuration, or propagation computation requirement changes.

\subsection{Physics Foundations and Modeling Variants}

RT techniques describe radio propagation using geometrical optics (GO) and the uniform theory of diffraction (UTD), which model the reflection, transmission, and edge diffraction mechanisms of EM waves \cite{Keller1962GO,Kouyoumjian1974UTD}. For a TX-RX pair, the channel transfer function (CTF), denoted by $H(t,f)$ at frequency $f$ and time $t$, can be written as:

\begin{equation}
\begin{split}
H(t,f) &= \sum_{k=1}^{N_p(t)} G_{\mathrm{TX}}(\varphi_D,\theta_D)\, a_k(t) \\
&\quad \times e^{-j\left(2\pi f\tau_k+\phi_k(t)\right)} G_{\mathrm{RX}}(\varphi_A,\theta_A),
\end{split}
\end{equation}
where $j=\sqrt{-1}$ and $N_p(t)$ denotes the number of resolved propagation paths at time $t$. 
$G_{\mathrm{TX}}(\varphi_D,\theta_D)$ and $G_{\mathrm{RX}}(\varphi_A,\theta_A)$ represent the directional antenna gains at the TX and RX for the departure and arrival angles $(\varphi_D,\theta_D)$ and $(\varphi_A,\theta_A)$, respectively. 
$a_k(t)$ denotes the complex attenuation of the $k$-th propagation path, which depends on propagation distance and interaction coefficients such as reflection, transmission, and diffraction determined by the environment geometry and material EM properties. 
$\tau_k$ and $\phi_k(t)$ represent the propagation delay and phase associated with the $k$-th path. This expression is the frequency-domain counterpart of the channel impulse response (CIR) in deterministic channel modeling \cite{RT}.

RT outputs are jointly determined by the maintained physical and operational inputs of the RCDT. As illustrated in Table~\ref{tab:rt_output_inputs}, the Geo-EM model provides the geometric and semantic representation of the propagation environment, while the operational node configuration specifies the TX/RX or BS/emitter-related link state, including node positions, antenna orientations, radiation characteristics, and simulation snapshots. Together, these two inputs determine the feasible propagation paths, path distances, interaction points, delay, and angular descriptors such as AoA/ZoA and AoD/ZoD. Material EM properties further determine how radio waves interact with contacted objects and materials, affecting reflection, transmission, diffraction, scattering, path loss, phase, polarization, and frequency-domain response. Finally, efficient-fidelity propagation computation determines how these inputs are converted into RT outputs under the runtime and refresh requirements of an operational RCDT.

This section establishes the common input-output logic required to understand HyperRT. The detailed theoretical foundations and implementation issues of each maintained input are discussed in the corresponding module sections, including Geo-EM model reconstruction in Section IV, material EM property retrieval and frequency-dependent variation in Section V, operational node configuration inference in Section VI, and efficient-fidelity propagation computation in Section VII.

\begin{table*}[!t]
\centering
\caption{Maintained inputs that determine RT outputs in an operational RCDT.}
\label{tab:rt_output_inputs}
\renewcommand{\arraystretch}{1.18}
\begin{tabular}{p{0.18\textwidth}p{0.4\textwidth}p{0.30\textwidth}}
\hline
\textbf{Maintained input} & \textbf{What it determines} & \textbf{Impact on RT outputs} \\
\hline
Geo-EM model
& Provides the geometric, material-label, and semantic representation of the propagation environment; constrains feasible propagation paths, interaction surfaces, interaction points, blockage conditions, and spatial consistency
& Path set, blockage, interaction-point coordinates, contacted objects/materials, and spatial consistency \\
\hline
Material EM properties
& Determine reflection, transmission, diffraction, scattering strength, and phase variation during wave-object interactions
& Path gain, path loss, phase, polarization, and frequency-domain response \\
\hline
Operational node configuration
& Specifies BS/emitter/TX/RX positions, orientations, antenna gains, radiation characteristics, working parameters, and link geometry; together with the Geo-EM model, determines path distances, delays, and departure/arrival angles
& Antenna gain, delay, path distance, AoA/ZoA, AoD/ZoD, link geometry, and received power \\
\hline
Efficient-fidelity propagation computation
& Determines how RT outputs are generated under given refresh requirements, runtime constraints, and fidelity requirements
& Runtime, resolution, update frequency, channel availability, and controllable channel-generation efficiency \\
\hline
\end{tabular}
\end{table*}

\subsection{From Conventional RT to High-Performance RT}

The computational cost of RT is dominated by ray-propagation environment intersection queries. 
For each ray, the solver repeatedly determines interaction points with the propagation environment and updates the ray trajectory after each reflection, penetration, or diffraction event. 
If $N$ denotes the number of geometric facets and $R$ the number of rays, intersection testing scales on the order of $\mathcal{O}(RN)$ per bounce.

High-performance RT substantially improves the computational feasibility of site-specific channel generation, but it does not by itself satisfy the requirements of RCDTs. Its primary contribution is to accelerate ray traversal, intersection testing, path search, and large-scale channel generation. These improvements are necessary, especially for city-scale propagation environments. However, RCDTs require more than fast computation. They require the continuous maintenance of the information on which the computation depends.

As compared in Table~\ref{tab:hp_rt_vs_operational_rcdt}, in conventional high-performance RT workflows, the Geo-EM model is often assumed to be available before simulation, material EM properties are selected from predefined values or calibrated offline, and BS/emitter configurations are treated as known inputs. The simulation is then executed as a task, and the results are analyzed afterward. This workflow is insufficient for operational RCDTs, where the propagation environment evolves, material EM properties may become inconsistent with measurements, operational node information may be incomplete or inaccurate, and channel outputs must be refreshed according to different application-driven timescales. Therefore, high-performance RT solves the computational bottleneck, but not the operational maintenance problem.

\begin{table*}[!t]
\centering
\caption{Difference between high-performance RT assumptions and operational RCDT requirements.}
\label{tab:hp_rt_vs_operational_rcdt}
\renewcommand{\arraystretch}{1.18}
\begin{tabular}{p{0.45\textwidth} p{0.45\textwidth}}
\hline
\textbf{Typical assumption in high-performance RT} & \textbf{Requirement in operational RCDTs} \\
\hline
The Geo-EM model is already constructed before the simulation
& The Geo-EM model should be automatically reconstructed and updated from multi-source measurements \\
\hline
Material EM properties are known, predefined, or selected from parameter tables
& Material EM properties should be calibrated or retrieved according to measurements and physical constraints \\
\hline
BS/emitter/TX/RX configuration is available and accurate
& Operational node configuration may be incomplete, outdated, or inaccurate, and therefore requires inference and calibration \\
\hline
Simulation is task-based and mainly performed offline
& Channel representation should be refreshed according to different operational timescales and application requirements \\
\hline
The main objective is to improve RT throughput
& The main objective is to maintain consistency between the channel representation and the physical world \\
\hline
\end{tabular}
\end{table*}

These developments have enabled high-performance RT frameworks capable of city-scale site-specific channel generation. 
Representative examples include distributed RT engines such as CloudRT \cite{He2019ComST}, which integrate hierarchical traversal structures with heterogeneous computing and scheduling.
\subsection{Remaining Limitations of High-Performance RT for RCDTs}

Despite substantial progress in computational acceleration, most existing RT techniques remain designed for offline simulation workflows \cite{new_7}. 
In such workflows, the propagation environment is reconstructed, mostly manually, in advance; simulations are executed under assumed or possible settings, and the results are analyzed afterward. However, this workflow paradigm differs fundamentally from the requirements of RCDTs, which require propagation modeling to operate continuously within a sensing–modeling-operation loop. 
Moreover, in RCDTs, the propagation environment evolves and must remain consistent with measurements and network updates. Hence, the following three structural gaps arise when conventional RT frameworks are used in RCDT contexts.

\paragraph{Inefficient Propagation Geo-EM Model Reconstruction} 
The geometry of the propagation environment is often insufficiently reconstructed from Geographic Information System (GIS) or computer-aided design (CAD) data and treated as static during simulation, making it difficult to incorporate continuous environmental updates.

\paragraph{Inaccurate material EM property}
Material EM properties are usually selected from predefined parameter libraries and assumed constant. 
However, in real environments, material characteristics vary with moisture, aging, weather conditions, and frequency dispersion \cite{67}, which can introduce modeling inconsistencies when these variations are not properly accounted for.

\paragraph{Unclear Transceiver Settings}
Operational node information, including location, antenna orientation, and radiation characteristics, is generally assumed to be known. 
In operational networks, such information may be inconsistent with the true deployment due to delayed database updates, restricted access, or manual recording errors \cite{80}.

\section{HyperRT: End-to-End Framework Overview}
\label{sec:framework}

Building on Section~\ref{sec:bg}, this section presents HyperRT as an operational framework for constructing RT-based RCDTs. The role of this section is to explain how these maintained inputs are organized, connected, updated, and finally converted into an RT-based RC representation. Detailed theories and implementation methods for each maintained input are left to the corresponding module sections. This section focuses on the framework-level procedure for assembling a concrete HyperRT workflow.

\begin{figure*}[!t]
\centering
\includegraphics[width=2\columnwidth]{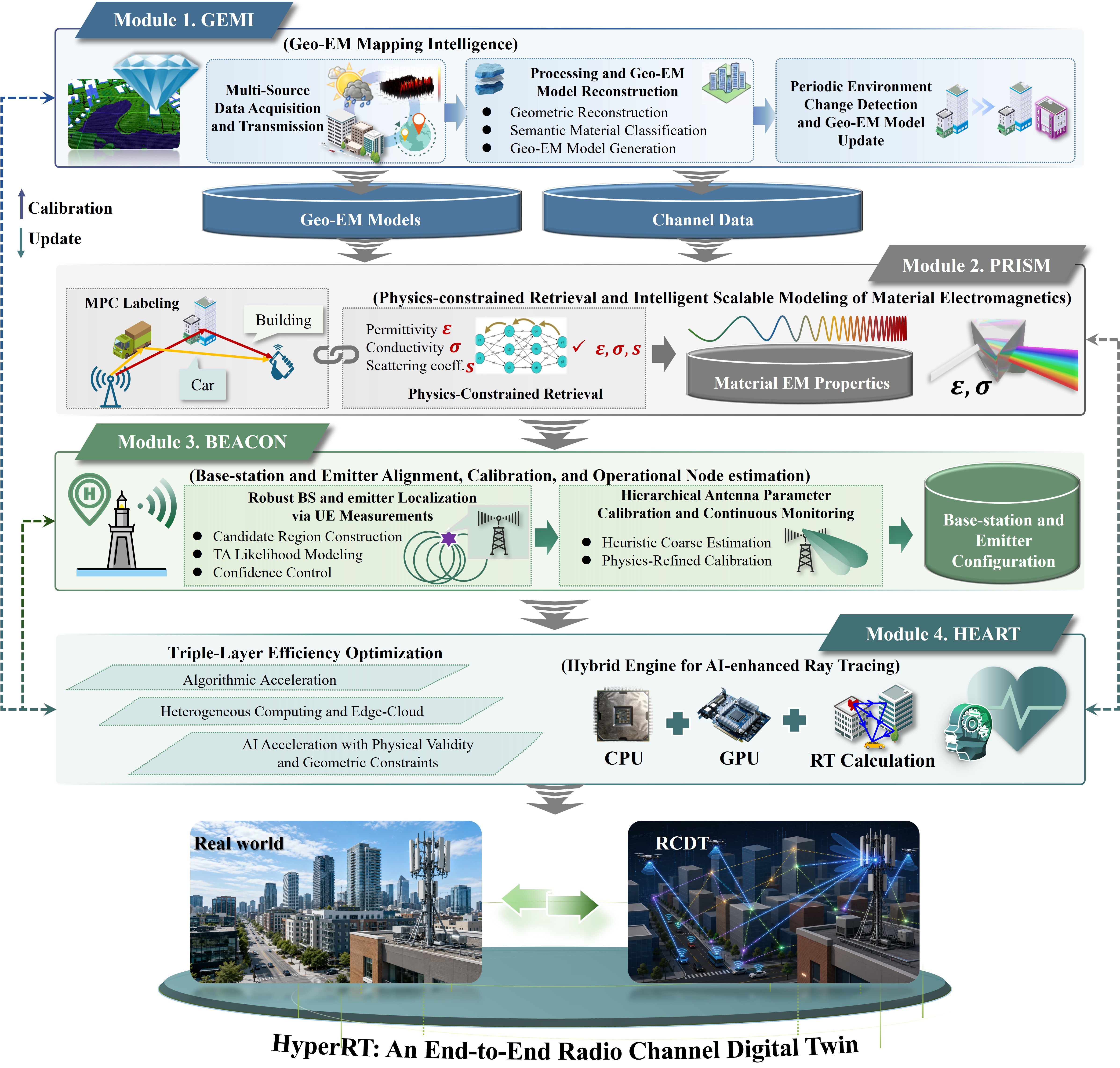}
\caption{HyperRT end-to-end workflow, integrating GEMI, PRISM, BEACON, and HEART modules.}
\label{fig:framework_hyperrt}
\end{figure*}

\subsection{Core Functional Modules}

HyperRT contains four coupled modules and one output layer, as illustrated in Fig.~\ref{fig:framework_hyperrt}.

\paragraph{\textbf{Geo-EM Mapping Intelligence (GEMI)}} GEMI automatically reconstructs and maintains a Geo-EM model of the propagation environment from multi-source measurements.
\paragraph{\textbf{Physics-constrained Retrieval and Intelligent Scalable Modeling of Material Electromagnetics (PRISM)}} PRISM refines material EM properties via measurement-aligned retrieval subject to physical constraints. 
\paragraph{\textbf{Base-station and Emitter Alignment, Calibration, and Operational Node estimation (BEACON)}} BEACON is a localization-and-calibration module that aims to obtain precise coordinates of BSs/emitters and calibrate antenna parameters for RT-oriented RCDTs.
\paragraph{\textbf{Hybrid Engine for AI-enhanced Ray Tracing (HEART)}} HEART executes performance-enhanced propagation computation using algorithmic optimization, heterogeneous computational resource acceleration, and AI technology. 
\paragraph{\textbf{The Output Layer}} It organizes the computed channels into object- and spatially consistent, temporally coherent representations suitable for communication evaluation, sensing interpretation, and system operation.

These components interact bidirectionally. The architectural rationale for HyperRT is therefore to separate but tightly connect the four maintained objects. GEMI maintains the Geo-EM model. PRISM maintains material EM properties. BEACON maintains operational node configuration. HEART maintains efficient-fidelity propagation computation and generates the RT-based RC representation. The purpose of the architecture is not only to execute RT faster but also to clarify which part of the RCDT should be updated when a mismatch occurs between simulated channels, measurements, and the propagation environment.

\begin{table*}[t]
\centering
\caption{Application-driven consistency requirements and their mapping to HyperRT modules across different update timescales}
\label{tab:operational_mapping}
\renewcommand{\arraystretch}{1.15}
\setlength{\tabcolsep}{4.5pt}
\begin{tabular}{p{5cm} p{3cm} p{5cm} p{1.4cm} p{2cm}}
\hline
\textbf{Representative application / operational task} & \textbf{Consistency target} & \textbf{Typical trigger} & \textbf{Module} & \textbf{Relative update timescale} \\
\hline
Link adaptation, beam management, mobile communication, sensing-coupled operation & Propagation calculation & UE position change, beam adjustment, blockage change & HEART & Fastest \\
Network calibration, BS- or emitter-side configuration correction & Node configuration & Serving BS change, antenna misalignment, inconsistent radiation configuration & BEACON & Second-fastest \\
Material-consistency maintenance, cross-band infrastructure deployment & Material EM properties & Humidity change, surface-state change, band switching & PRISM & Third \\
Map update, new construction work & Propagation environment & Building modification, temporary-facility change, tree change, large-structure change & GEMI & Slowest \\
\hline
\end{tabular}
\end{table*}

\subsection{End-to-End Workflow and Module Interfaces}

The end-to-end workflow of HyperRT proceeds from measurements and environment data to a structured RC representation. Multi-source measurements, including images, point clouds, GPS position, radar data, infrared data, and channel data, first enter GEMI. These inputs may describe the propagation environment from different sources, such as sensing, mapping, or reconstruction. GEMI reconstructs the geometric-semantic backbone and initializes material EM properties; PRISM refines the material EM-property layer. At this stage, the initial Geo-EM model maintains a digital propagation environment in which RT paths can be searched and interpreted.

The workflow then refines the EM behavior of the materials in the environment. PRISM receives the Geo-EM model, channel measurement data, and material semantic information, retrieves or updates material EM properties under physical constraints, and produces measurement-aligned material parameters for HEART.  The updated material EM properties are associated with the Geo-EM model and become the basis for computing reflection, transmission, diffraction, scattering, phase variation, polarization behavior, etc. Accordingly, PRISM outputs an updated Geo-EM model that couples the geometry with calibrated material EM properties.

After determining material EM properties, the workflow aligns the operational nodes. BEACON receives UE measurements, available BS/emitter information, channel measurement data, and the Geo-EM model, updates operational node configuration, and produces the calibrated BS/emitter-related inputs required by HEART. The output of this module includes BS/emitter location, antenna orientation, and other available working parameters. This step is essential because path distances, delays, departure and arrival angles, antenna gains, and link geometry are determined by both the Geo-EM model and the relative configuration of the operational nodes.

After the Geo-EM model, material EM properties, and operational node configuration have been prepared or updated, HEART performs efficient-fidelity propagation computation. HEART receives the maintained Geo-EM model, material EM properties, operational node configuration, and channel-generation requirement. It then produces the RT-based RC representation.  Its output includes both link-level channel quantities and path-level descriptors, e.g., received power, CTF, per-ray CTF, frequency information, multipath structure, path and angular descriptors, and object-level interaction semantics mentioned in Section~\ref{sec:bg}. In this interface design, HEART is the computational engine, while GEMI, PRISM, and BEACON provide the maintained inputs that ensure the computation is physically and operationally valid.

\subsection{Operational Maintenance, Refresh Logic, and Computational Control}

This modular closed-loop design enables HyperRT to meet refresh requirements from network operations, maintaining consistency, physical interpretability, and runtime compatibility.
In HyperRT, this operational requirement is reflected in the multi-timescale maintenance of the electric-field calculation, node configuration, material EM properties, and propagation environment, each of which is driven by a distinct type of consistency demand.
Table~\ref{tab:operational_mapping} summarizes representative operational tasks, their corresponding consistency targets, and their mappings to the HyperRT modules.

As shown in Table~\ref{tab:operational_mapping}, operational refresh is maintained according to different update triggers and timescales.
The propagation calculation is the fastest update layer powered by HEART because it directly supports ongoing link adaptation and sensing-related operations, which are often triggered by UE position changes, beam adjustments, and blockage changes.
BS/emitter configurations are updated by BEACON when newly collected UE measurements indicate serving-node ambiguity or antenna configuration inconsistency.
Material EM properties are recalibrated by PRISM when humidity changes, surface-state changes, band switching occurs, or persistent model residuals suggest that the maintained set of material EM properties is no longer reliable.
The Geo-EM model is updated by GEMI on the slowest timescale, since it is driven by structural changes in the propagation environment.

This operational maintenance and update logic is further supported by heterogeneous computing.
Control-heavy tasks, such as Geo-EM model updates and scheduling, are assigned to CPUs, while computationally intensive ray traversal and propagation calculations are offloaded to GPUs.
In this way, HyperRT coordinates module-specific updates to meet practical network operational requirements through a multi-timescale workflow.

\subsection{From CloudRT to HyperRT: Evolution Toward Operational Digital Twins}

CloudRT laid an important foundation for scalable deterministic channel modeling by demonstrating that RT can be engineered as a high-performance, cloud-based simulation platform \cite{He2019ComST}. Its architecture addressed key challenges in computational complexity, distributed storage, and measurement-aligned calibration within the 5G evaluation requirements. Yet it is noted that CloudRT is computation-centric, whereas HyperRT is framework-centric.

HyperRT inherits CloudRT’s RT foundation, but moves from a channel-computation platform to an end-to-end RCDT framework. The evolution is therefore centered on upgrading RT from an offline high-performance simulator to an online, automated, and dynamically refreshable RCDT framework. Several capability shifts characterize this evolution:

\paragraph{\textbf{From task-based execution to closed-loop operation}}
CloudRT executes user-defined simulation tasks in a cloud workflow. HyperRT embeds RT within a closed-loop pipeline in which Geo-EM model reconstruction, material EM property retrieval, BS and emitter configuration inference, and efficient-fidelity propagation computation are interconnected. The system is no longer triggered solely by simulation requests, but also by measurement discrepancies and updates to the propagation environment.

\paragraph{\textbf{From static propagation environment modeling to refreshable Geo–EM representation}}
CloudRT assumes pre-built environment models and calibrated material EM properties. HyperRT introduces automated GEMI and PRISM, enabling periodic structural refresh and parameter re-optimization. This supports long-term evolution of the propagation environment and city-scale operational deployment.

\paragraph{\textbf{From calibration support to object-consistent RCDT output}}
CloudRT demonstrated measurement-aligned calibration for RT. HyperRT extends this concept by preserving ray genealogy and object-aware attribution, allowing channel outputs to remain structurally consistent with the propagation environment. This is particularly relevant for ISAC-oriented, object-resolvable channel analysis in 6G.

\paragraph{\textbf{From cloud-centric computing to heterogeneous execution}}
CloudRT relies on distributed CPU clusters and optional GPU acceleration to scale throughput. HyperRT further integrates heterogeneous CPU–GPU partitioning with multi-resolution modeling to achieve controllable runtime for continuous channel generation while maintaining batch throughput.

It is also noted that the reader need not treat HyperRT as a black-box RT simulator. Instead, the reader can construct an operational RCDT by identifying the required channel representation, maintaining the four core objects, connecting GEMI, PRISM, BEACON, and HEART through their input-output interfaces, and applying the refresh logic to keep the representation consistent with the physical world. The upcoming sections explain the underlying theories and methods for each module: GEMI in Section~\ref{sec:gemi}, PRISM in Section~\ref{sec:prism}, BEACON in Section~\ref{sec:beacon}, and HEART in Section~\ref{sec:heart}.

\subsection{Roles Within the Channel Modeling Ecosystem}

Channel modeling for wireless systems spans several complementary paradigms. 
SCMs remain indispensable for city-scale system evaluation and standardization, where computational efficiency and reproducibility are critical \cite{Zhang2010GBSM}. 
RT frameworks provide deterministic channel modeling with strong physical interpretability, making them widely used for coverage prediction, deployment planning, and performance benchmarking \cite{He2019ComST}. 
These approaches address different modeling needs and continue to coexist within the wireless research and engineering community.

Within this ecosystem, HyperRT represents an operational extension of deterministic channel modeling toward RCDTs. 
Its central capability lies in maintaining a continuously aligned Geo-EM model that links propagation environment, material EM properties, BS and emitter configurations, and measured propagation behavior. 
Through automated Geo-EM model reconstruction, measurement-aligned material EM property retrieval, BS and emitter configuration inference, and efficient-fidelity propagation computation, the framework forms a closed operational loop from multi-source measurements to channel generation. 

\begin{table*}[t]
\centering
\caption{System-Level Comparison of Channel Modeling Paradigms}
\label{tab:taxonomy}
\begin{tabular}{lcccc}
\toprule
\textbf{Aspect} & \textbf{SCMs} & \textbf{Conventional RT} & \textbf{High-Performance RT} & \textbf{HyperRT} \\
\midrule
Site-specific Fidelity & Low & High & High & \textbf{High} \\
Refreshing Capability & High & Low & Limited & \textbf{High} \\
End-to-End Automation & High & Low & Partial & \textbf{High} \\
Dynamic Objects & Statistical & Limited & Partial & \textbf{Object-Aware} \\
ISAC Support & Partial & Limited & Partial & \textbf{Full} \\
Multi-band Support & Partial & Partial & Limited & \textbf{Cross-Band Extensible} \\
AI Integration & None & None & Limited & \textbf{Physics-Aware AI Integration} \\
Interpretability & Low & High & High & \textbf{High} \\
\bottomrule
\end{tabular}
\end{table*}

Table~\ref{tab:taxonomy} summarizes the primary capability axes across representative modeling approaches, emphasizing operational dimensions such as automation, dynamic environment consistency, and interpretability. 
In this landscape, the HyperRT framework functions as an operational RCDT engine that bridges deterministic channel modeling and continuously updated channel representations.

\section{GEMI: Geo-EM Mapping Intelligence}
\label{sec:gemi}

For operational RCDTs, Geo-EM model reconstruction emphasizes RT readiness alongside visual realism. GEMI (https://www.wista.global/hyperrt/gemi)  converts multi-source measurements of the propagation environment into an RT-ready Geo-EM model. In this section, the focus is on the technical pipeline used by GEMI: how images, point clouds, channel measurements, positioning information, and meteorological variables are synchronized, processed, reconstructed, labeled, simplified, and updated so that the resulting model can be used by RT.  It first defines the input-output contract, then describes the technical chain used by GEMI, and finally gives the operational settings required to instantiate the chain.

\subsection{Inputs and Outputs of GEMI}

The input to GEMI is a synchronized measurement package containing four categories of data: (i) geometric observations, including multi-view oblique images and, when available, point clouds; (ii) channel measurements, recorded as CIR or CTF streams with acquisition timestamps; (iii) positioning information of the measurement equipment, including longitude, latitude, altitude, and time; (iv) meteorological variables, including temperature, humidity, and pressure. These data are aligned by timestamps after being sent to the computing center.

The output of GEMI is an RT-ready Geo-EM model that integrates geometry, semantics, material labels, and initial material EM properties. Its primary role is to reconstruct and maintain the geometric structure of the propagation environment, including surfaces, edges, object boundaries, and mesh-based representations required by RT. On top of this geometric structure, GEMI assigns semantic material labels and initializes the corresponding material EM properties using empirical values from standards, published literature, or existing material parameter databases. These initial EM values make the Geo-EM model directly usable by the RT engine, while PRISM can further refine the material EM-property layer when channel measurements are available.

\subsection{Technical Principle: Propagation-Oriented Image-to-Model Transformation}

\begin{figure*}[!t]
\centering
\includegraphics[width=1.8\columnwidth]{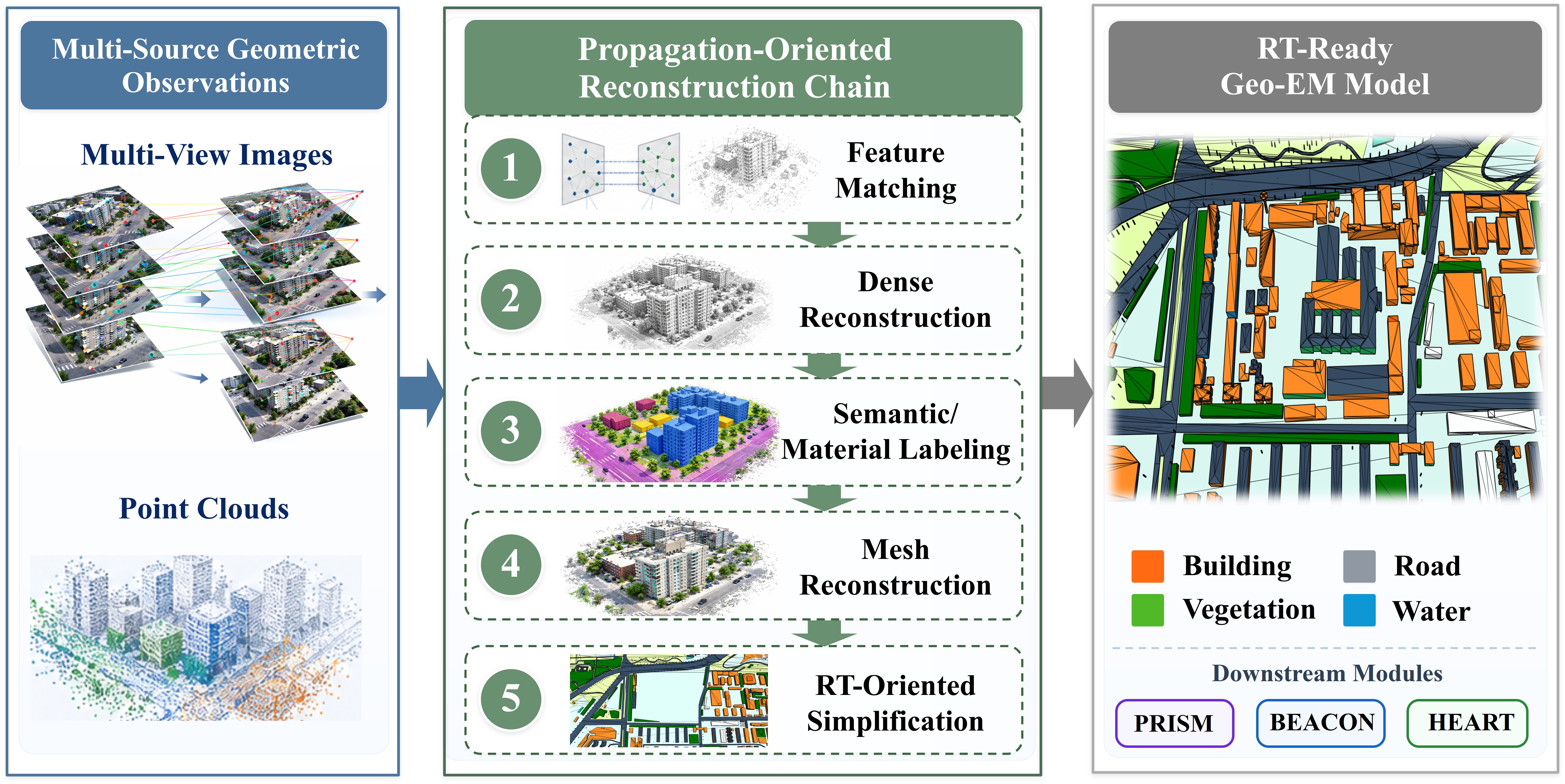}
\caption{Representative GEMI operational pipeline and reconstruction outputs in a field deployment.}
\label{fig:gemi_experiment}
\end{figure*}

GEMI follows a three-stage transformation from measurements to an RT-ready Geo-EM model, as illustrated in Fig.~\ref{fig:gemi_experiment}. 
Stage~1 acquires and transmits synchronized multi-source measurements. Stage~2 reconstructs the Geo-EM model through feature matching, sparse reconstruction, dense reconstruction, semantic/material labeling, mesh generation, texturing, and propagation-oriented simplification. Stage~3 compares newly acquired observations with the maintained model and updates only the affected regions.

The technical target of GEMI is to transform images and point clouds into a model that preserves RT-relevant structures. Dominant planar surfaces such as facades, roofs, walls, and road surfaces must retain stable orientation, planar extent, and structural continuity for reflection calculation \cite{Mesh_simplification2021, Modesto2025OJCOMS}. Similarly, sharp edges, corners, and wedge-like structures must retain location, orientation, and adjacency for diffraction modeling  \cite{Kouyoumjian1974UTD, Chen2024DiffractionScatteringAware}. Meanwhile, semantic boundaries between material classes must also be preserved, as they provide priors for material EM property retrieval \cite{67}.

GEMI implements this target through a sequential reconstruction chain. Multi-view image processing begins with feature extraction and matching using the Scale-Invariant Feature Transform (SIFT) \cite{lowe2004distinctive, SIFT} and SuperPoint \cite{detone2018superpoint, SuperPoint}. Since raw correspondences may contain mismatches due to viewpoint changes, occlusion, or repeated structures, random sample consensus (RANSAC) \cite{fischler1981random, RANSAC} and MAGSAC++ \cite{MAGSAC++} are used to remove geometrically inconsistent matches. Structure-from-motion (SfM) \cite{SfM2019} then estimates camera poses and sparse geometry from the retained correspondences. In dynamic or sequential sensing scenarios, simultaneous localization and mapping (SLAM)-based approaches can be used to jointly recover geometry and track pose. Bundle adjustment (BA) \cite{triggs2000bundle, BA} further refines camera poses and sparse geometry by minimizing multi-view reprojection errors.

The sparse model is then densified. GEMI uses multi-view stereo (MVS), including PatchMatch-style dense reconstruction pipelines and learning-based MVS methods \cite{MVS2024,MMVSNET}, to generate dense point clouds or depth-consistent surface representations. The dense geometry is processed for semantic/material labeling. Before segmentation, the point cloud may be normalized, downsampled, or voxelized. PointNet++ \cite{Pointnet++} and RandLA-Net \cite{semantic_segmentation2022} classify reconstructed elements into categories such as buildings, roads, vegetation, and fences, and the predicted labels are mapped back to the corresponding geometric components.

After labeling, Poisson surface reconstruction \cite{kazhdan2006poisson} generates continuous surfaces from point clouds, and texture mapping is performed through multi-view image fusion. The resulting textured mesh is simplified for propagation modeling through polygon merging, vertex clustering, and edge collapse \cite{Mesh_simplification2021,Mesh_simplification2024}. During simplification, changes that alter surface normals, planar extent, or edge continuity are limited because these quantities directly affect predictions of reflection and diffraction \cite{Mesh_simplification2021, Modesto2025OJCOMS}. The same reconstruction chain can be applied locally to affected regions, forming the technical basis for GEMI's partial update capability.

\subsection{GEMI Workflow: From Measurements to a Maintained Geo-EM Model}

\begin{algorithm}[t]
\caption{Three-stage GEMI workflow for Geo-EM modeling}
\label{alg:gemi}
\begin{algorithmic}[1]
\Require Target scenario, multi-source measurement equipment, communication links, and a computing center
\Ensure Maintained RT-ready Geo-EM model with periodic partial updates

\Statex \textbf{Stage~1: data acquisition and transmission}
\State Define the acquisition scope according to the RT-relevant propagation environment
\State Acquire synchronized geometric observations, channel measurements, positioning information, and meteorological variables
\State Transmit the collected data to the computing center and align measurement streams by timestamps

\Statex \textbf{Stage~2: processing and Geo-EM model reconstruction}
\State Reconstruct sparse and dense geometry from multi-view observations
\State Assign EM-oriented semantic/material labels to reconstructed components
\State Construct mesh-based models and apply propagation-oriented simplification
\State Select the Geo-EM model granularity according to simulation objective, frequency band, environmental scale, and required propagation features
\State Export the RT-ready Geo-EM model to downstream HyperRT modules

\Statex \textbf{Stage~3: change detection and partial Geo-EM model update}
\State Periodically acquire new observations and compare them with the maintained model
\State Select affected regions using geometry-change criteria tied to model resolution and sensing noise
\State If no affected region is detected, retain the current Geo-EM model
\State Otherwise, reprocess affected regions and integrate updated components into the maintained Geo-EM model
\end{algorithmic}
\end{algorithm}

Algorithm~\ref{alg:gemi} summarizes the three-stage workflow of GEMI. The technical principle behind the reconstruction block has been described above; this subsection explains how each workflow stage should be instantiated in deployment. In Stage~1, the main implementation setting is the acquisition scope. The measurement route should cover objects expected to participate in RT interactions for the target scenario. In the GEMI workflow, multi-view oblique images are acquired to cover building outlines, facades, roofs, road surfaces, vegetation, and surrounding structures. Reliable reconstruction requires sufficient image overlap; the original workflow uses typical forward and side overlaps of approximately 70\% and 50\%, respectively \cite{UAV-Planning}. When point-cloud acquisition is available, it should be included to improve geometric accuracy and preserve elevation variation.

Stage~1 also requires synchronized transmission. The four measurement streams defined above should remain time-aligned across equipment so that geometry, channel observations, positions, and environmental conditions from the same measurement period can be processed jointly. After acquisition, the collected data are transmitted to the computing center. 4G/5G communication can be used when network coverage is available, while satellite communication provides an alternative path for remote or coverage-limited regions.

Stage~2 is the RT-oriented model granularity. GEMI does not always keep the finest visual reconstruction. The selected granularity should depend on the simulation objective, frequency band, environmental scale, and required propagation features. The original GEMI setting supports city-level modeling with 20~m resolution, zone-level modeling with 5~m resolution, and street-level modeling with 1~m resolution. It also supports geometric models ranging from simplified building blocks to detailed building models with facade-level features up to the decimeter level. For tasks requiring detailed reflection, diffraction, or blockage analysis, surface orientation and edge continuity should be preserved more strictly; for larger-scale tasks, coarser representations can reduce RT runtime.

The third stage is the change detection and partial Geo-EM model update. GEMI compares new observations with the maintained model and selects affected regions according to geometric differences. The original workflow identifies changes through point-cloud deviations, surface displacement, and the appearance or disappearance of objects. A practical starting rule is to mark a local region as affected when the high-percentile point-cloud deviation or surface displacement exceeds the distance-change threshold, denoted by $T_d$:
\begin{equation}
T_d=\max(3\sigma_g,\eta\Delta_m),
\end{equation}
where $T_d$ is the threshold used for local geometry-change detection, $\Delta_m$ is the spatial resolution of the maintained Geo-EM model, $\sigma_g$ is the estimated geometric noise level of sensing and registration, and $\eta$ is a resolution-dependent coefficient. The coefficient $\eta$ can be initialized in the range of 0.05--0.10 for routine structural refreshes and reduced to 0.02--0.05 for blockage-sensitive, high-frequency, or facade-level analysis. In addition, GEMI should trigger an update when the normal direction of a dominant reflecting surface changes by approximately 5--10 degrees, when a dominant planar boundary shifts by more than $T_d$, when a diffraction edge becomes discontinuous under the selected model resolution, or when a newly appearing object can alter a candidate blockage, reflection, or diffraction structure for the target Tx/Rx configuration.

Once an affected region is selected, GEMI reacquires the required measurements for that region, applies the reconstruction chain locally, and replaces outdated geometry and associated semantic/material labels in the maintained Geo-EM model. Regions without detected changes remain unchanged. In the original implementation, the full Stage~2 reconstruction pipeline processes approximately 1~km$^2$ in about 30~min. This runtime is suitable for periodic structural refreshes, while per-snapshot channel updates are handled by HEART.

\subsection{Accuracy of GEMI}

GEMI accuracy should be assessed from both geometric reconstruction and material segmentation perspectives.

\subsubsection{Geometry Reconstruction Accuracy}

\begin{figure*}[!t]
\centering
\includegraphics[width=1.8\columnwidth]{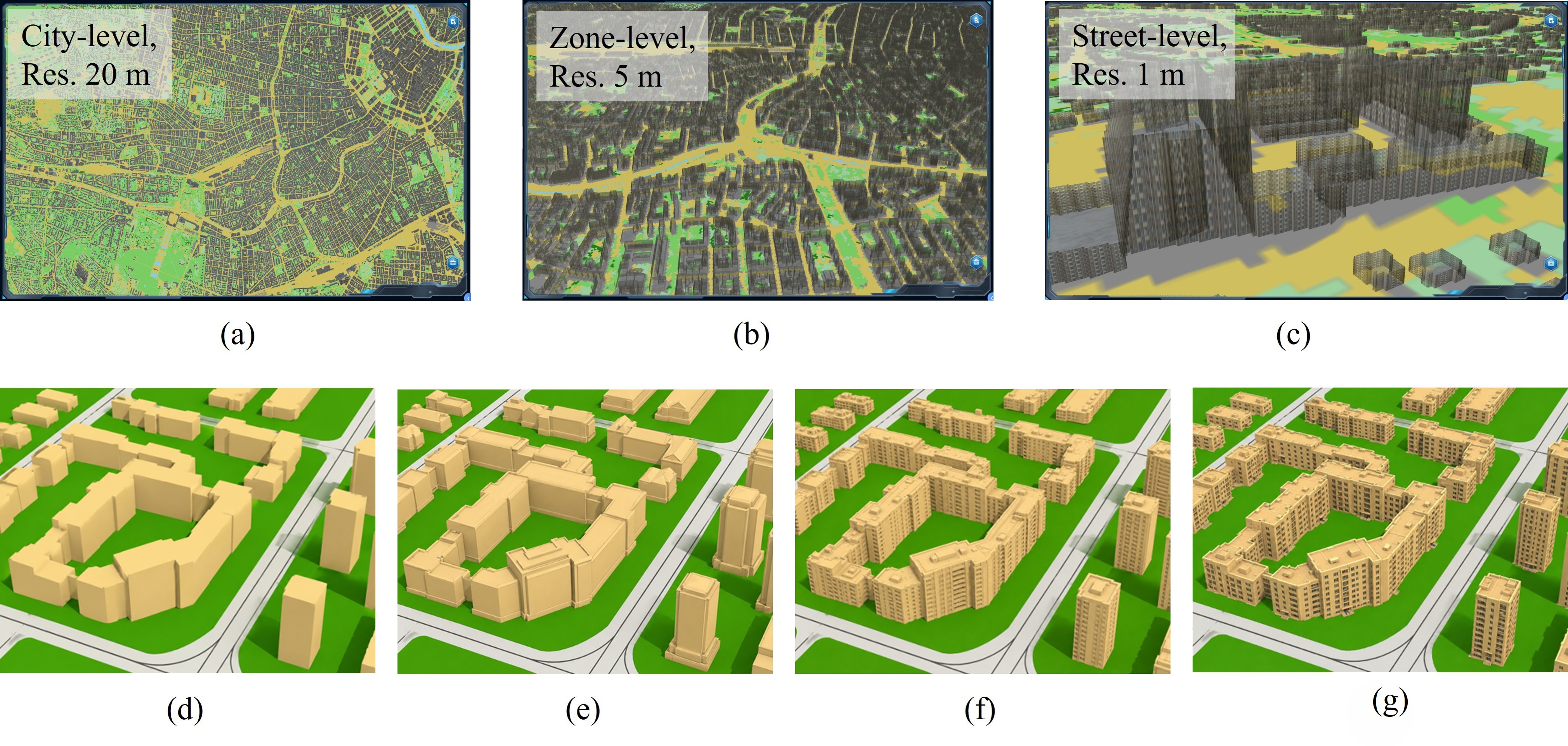}
\caption{Multi-resolution and multi-fidelity geometric modeling in GEMI. (a)--(c) Map grids with different spatial resolutions, including city-level modeling with 20~m resolution, zone-level modeling with 5~m resolution, and street-level modeling with 1~m resolution. (d)--(g) Geometric models with different levels of detail, ranging from simplified building blocks to detailed building models with finer structural and facade-level features.}
\label{fig:gemi_accuracy}
\end{figure*}

The geometric reconstruction accuracy of GEMI can reach the decimeter level when high-quality sensing data are available. However, the geometry used for propagation simulation is not necessarily kept at the finest reconstruction resolution. Instead, GEMI supports propagation-oriented, scale-adaptive simplification, in which geometric details are retained or removed based on their expected impact on EM propagation and the target simulation scale. For example, Fig.~\ref{fig:gemi_accuracy} illustrates the multi-resolution and multi-fidelity modeling capability of GEMI. Figs.~\ref{fig:gemi_accuracy}(a)--(c) show map grids at different spatial resolutions (Res. in the figure) for different scales of simulation, including city-level modeling with a resolution of 20~m, zone-level modeling with a resolution of 5~m, and street-level modeling with a resolution of 1~m. In addition, Figs.~\ref{fig:gemi_accuracy}(d)--(g) demonstrate different geometric modeling fidelities, ranging from simplified building blocks to more detailed building models with finer structural and facade-level features up to the decimeter level. Therefore, the effective GEMI accuracy should be interpreted jointly with the simulation objective, frequency band, environmental scale, and required propagation features.

\subsubsection{Material Segmentation Accuracy}

In addition to geometry, GEMI also includes material segmentation, which provides semantic and EM priors for material-aware propagation modeling. Table~\ref{tab:gemi_material_segmentation} illustrates the material segmentation accuracy for representative classes. The average recognition accuracy reaches 85.10\%, with class-wise accuracies of 84.94\% for buildings, 79.49\% for roads, 84.84\% for vegetation, 92.29\% for water, and 83.92\% for bare soil. These results indicate that GEMI can provide quantitative support for both geometric reconstruction and material-aware propagation modeling.

\begin{table}[!t]
\centering
\caption{Material segmentation accuracy of GEMI.}
\label{tab:gemi_material_segmentation}
\begin{tabular}{l c}
\hline
Material & Recognition Accuracy (\%) \\
\hline
Building & 84.94 \\
Road & 79.49 \\
Vegetation & 84.84 \\
Water & 92.29 \\
Bare soil & 83.92 \\
\hline
Average & 85.10 \\
\hline
\end{tabular}
\end{table}
\vspace{-0.2cm}

\section{PRISM: Physics-constrained Retrieval and Intelligent Scalable Modeling of Material Electromagnetics}
\label{sec:prism}

Material EM properties directly affect reflection, transmission, scattering, and diffraction in RT calculations \cite{newref6}. PRISM (https://www.wista.global/hyperrt/prism) estimates material EM properties that are consistent with channel measurements and the maintained Geo-EM model. This section first defines the input-output contract, then explains where material EM properties enter the RT computation, and finally provides the operational steps for measurement-aligned retrieval of material EM properties.

\begin{figure*}[!t]
\centering
\includegraphics[width=2\columnwidth]{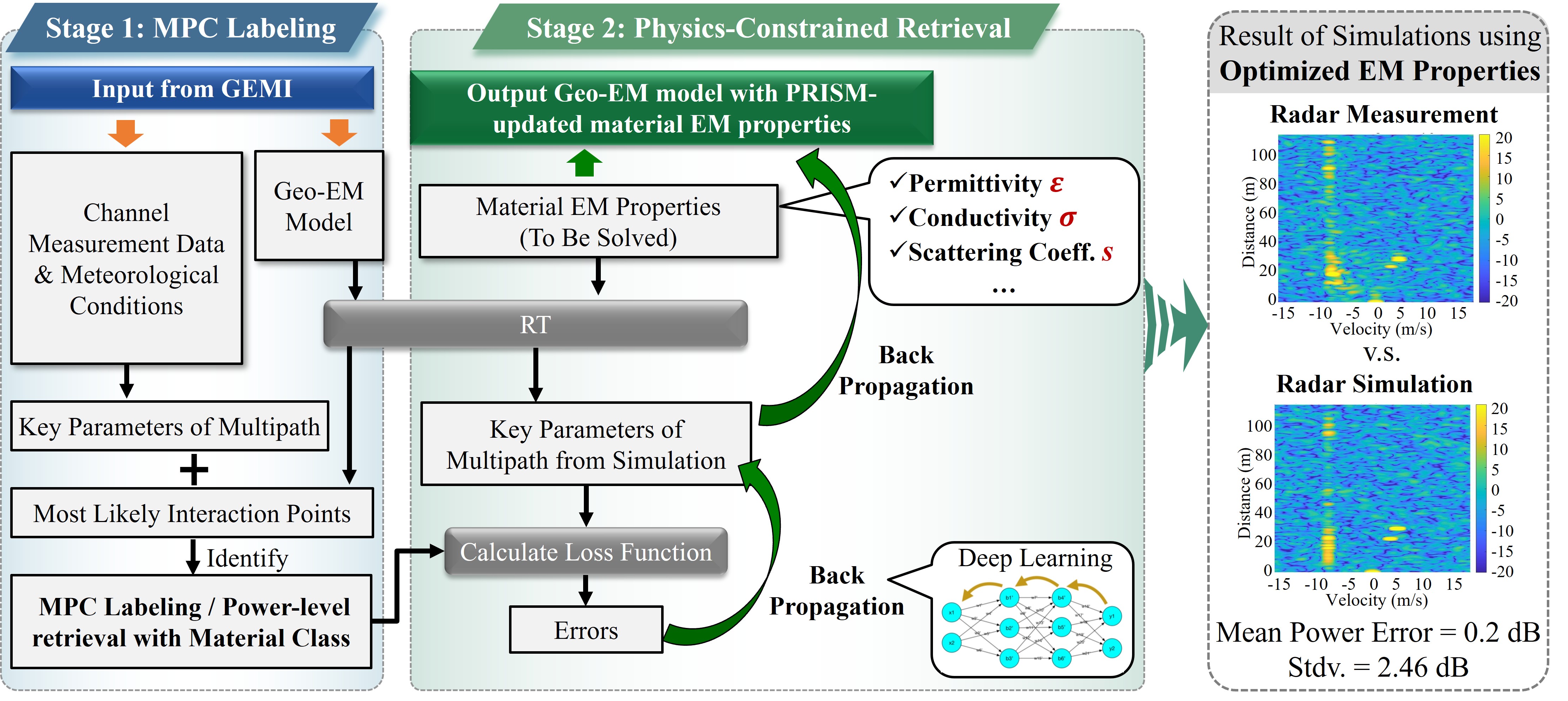}
\caption{PRISM workflow for physics-constrained material EM property retrieval.}
\label{fig:EM}
\end{figure*}

\subsection{Inputs and Outputs of PRISM}

PRISM receives four types of inputs: (i) the RT-ready Geo-EM model produced by GEMI, including geometry, semantic/material labels, and candidate interaction surfaces. (ii) Channel measurement data, such as CIR or CTF measurements from which multipath component (MPC) characteristics can be extracted. (iii) Material-class prior and constraints, including laboratory values, ITU-R values, building type, construction year, facade category, land-use information, remote sensing, or sparse measurement campaigns. (iv) The operational context, especially frequency band, antenna patterns, and meteorological conditions, because material EM properties may vary with frequency, humidity, surface state, and environmental conditions. PRISM receives the RT-ready Geo-EM model produced by GEMI and updates the material EM properties of the materials and surfaces represented in the Geo-EM model.

The output of PRISM is the Geo-EM model with PRISM-updated material EM properties. In radio-frequency RT, the retrieved parameters include relative permittivity $\varepsilon$, conductivity $\sigma$, scattering coefficient $S$, and effective surface roughness $\alpha_R$. In multi-band RCDTs, the output also includes band-specific parameterizations because the same physical material may require different interaction laws across the sub-6~GHz, mmWave, THz, and optical bands.

\subsection{Technical Principle: Where Material EM Properties Enter RT}

Before discussing retrieval strategies, it is important to describe where material EM properties enter deterministic channel modeling.
In RT calculation, EM interactions between waves and objects are typically described using high-frequency asymptotic methods such as GO and UTD \cite{Keller1962GO,Kouyoumjian1974UTD}. 
These formulations determine how EM waves are reflected, penetrated, scattered, and diffracted.

Within these formulations, material EM properties are explicitly incorporated into propagation calculations via the interaction coefficients/variables used in the field computations. 
For example, reflection at a smooth interface is governed by the Fresnel equations, in which the reflection coefficient depends on the material's relative permittivity and the incident angle. 
For perpendicular polarization, the Fresnel field reflection coefficient, denoted by $r_\perp$, and the corresponding power reflection coefficient, denoted by $R_s$, can be expressed as
\begin{equation}
r_\perp =
\frac{\cos\theta_i - \sqrt{\widetilde{\varepsilon}_r - \sin^2\theta_i}}
{\cos\theta_i + \sqrt{\widetilde{\varepsilon}_r - \sin^2\theta_i}},
\qquad
R_s = |r_\perp|^2 ,
\label{eq:fresnel_perpendicular}
\end{equation}
where $\widetilde{\varepsilon}_r$ denotes the complex relative
permittivity of the reflecting medium and $\theta_i$ is the
incident angle measured with respect to the surface normal. Under the $\exp(\mathrm{j}\omega t)$ time convention, the complex relative permittivity is expressed as
\begin{equation}
\widetilde{\varepsilon}_r
=
\varepsilon_r
-
\mathrm{j}\frac{\sigma}{\omega\varepsilon_0},
\label{eq:complex_permittivity}
\end{equation}
where $\varepsilon_r$ is the real relative permittivity, $\sigma$
is the electrical conductivity, $\omega$ is the angular frequency,
and $\varepsilon_0$ is the vacuum permittivity. Here, $r_\perp$ is the coefficient used in the electric-field calculation, whereas $R_s$ describes the corresponding reflected
power ratio.

For a smooth surface, the reflected field is determined by the Fresnel field reflection coefficient. For an electromagnetically rough or heterogeneous surface, part of the Fresnel-reflected energy may be redistributed from the coherent specular component into directional scattering. This redistribution is represented by reducing the field reflection coefficient applied to the coherent reflected ray before computing its path contribution. The effective perpendicular-polarized reflection coefficient, denoted by $r_{\perp,\mathrm{eff}}$, is written as
\begin{equation}
r_{\perp,\mathrm{eff}}
=
R_{\mathrm{red}} r_\perp,
\qquad
R_{\mathrm{red}} \simeq \sqrt{1-S^2}, \quad 0\le S\le 1 ,
\label{eq:effective_fresnel_perpendicular}
\end{equation}
where $R_{\mathrm{red}}$ is the reflection reduction factor and $S$ is the scattering coefficient. This relation means that a larger $S$ weakens the coherent reflected field and transfers more energy into the scattering component.  Here, $S$ is a field-amplitude scattering coefficient, such that
$S^2$ represents the fraction of the Fresnel-reflected power
assigned to diffuse scattering, while $1-S^2$ represents the fraction retained in the coherent specular component. This
power-partition relation is specific to the effective roughness
scattering model and related ray-tracing implementations, and
should not be interpreted as a universal Fresnel correction for all rough surfaces.

In addition to reflection, rough surfaces can produce directional scattering that redistributes EM energy. 
Such effects are commonly described using directional scattering models \cite{scattering}, which introduce parameters such as the $S$ and the equivalent surface roughness $\alpha_R$. 
Rough surfaces introduce directional scattering and may redistribute part of the incident energy not only around the reflection direction but also around the incident-direction lobe. Therefore, PRISM adopts a double-lobe directional scattering model to represent both the reflection-side scattering component and the back-scattering-related component. 
For an elemental rough surface patch, the squared magnitude of the scattered field contribution, denoted by $|E_s|^2$, can be written as
\begin{equation}
\begin{aligned}
|E_s|^2
&=
E_i^2
\left(\frac{S K}{r_i r_s}\right)^2
\frac{dA\cos\theta_i}{F_{\alpha_i,\alpha_R}}
\Bigg[
\Lambda
\left(\frac{1+\cos\psi_R}{2}\right)^{\alpha_R}
\\
&\qquad\qquad\qquad\qquad
+
(1-\Lambda)
\left(\frac{1+\cos\psi_i}{2}\right)^{\alpha_i}
\Bigg],
\end{aligned}
\label{eq:double_lobe_scattering}
\end{equation}
where $E_i$ is the incident field strength, $K$ 
is a constant depending on the amplitude of the impinging wave \cite{scatter2}, $r_i$ and $r_s$ denote the incident and scattering distances, $dA$ is the differential surface element, and $\theta_i$ is the incident angle measured with respect to the surface normal. The parameter $\psi_R$ denotes the angular deviation between the scattering direction and the reflection direction, whereas $\psi_i$ denotes the angular deviation between the scattering direction and the incident-direction lobe. The exponents $\alpha_R$ and $\alpha_i$ control the widths of the reflection-side lobe and the incident-direction lobe, respectively, with larger values corresponding to narrower lobes. The repartition factor $\Lambda\in[0,1]$ controls the relative contribution of the two lobes; when $\Lambda=1$, the model reduces to the single-lobe directional scattering model. Specifically, to keep the scattered-field amplitude consistent with the transmitted power and antenna gain, the field scaling factor, denoted by $K$ \cite{scatter2}, is first defined as
\begin{equation}
K=\sqrt{60G_tP_t},
\label{eq:scattering_K}
\end{equation}
where $G_t$ is the transmit antenna gain in the considered departure direction, and $P_t$ is the input power of the TX antenna.
The normalization factor in \eqref{eq:double_lobe_scattering}, denoted by $F_{\alpha_i,\alpha_R}$, is introduced to preserve the power balance of the double-lobe scattering pattern and can be expressed as
\begin{equation}
F_{\alpha_i,\alpha_R}
=
\Lambda F_{\alpha_R}
+
(1-\Lambda)F_{\alpha_i},
\label{eq:double_lobe_normalization}
\end{equation}
where $F_{\alpha_i,\alpha_R}$ is the normalization factor of the double-lobe directional scattering pattern, $F_{\alpha_R}$ is the normalization factor of the reflection-side scattering lobe, and $F_{\alpha_i}$ is the normalization factor of the incident-direction scattering lobe. The term $F_{\alpha_R}$ normalizes the lobe centered around the reflection direction, and $F_{\alpha_i}$ normalizes the lobe centered around the incident-direction lobe. Therefore, $S$ determines the scattered-field strength, while $\alpha_R$, $\alpha_i$, and $\Lambda$ determine how the scattered energy is distributed between and within the two lobes.

Because RT evaluates the field contribution of each interaction sequentially, inaccuracies in material EM properties can propagate through successive reflections, penetrations, diffractions, and scattering, leading to accumulated modeling errors in the reconstructed multipath channel. Therefore, the channel representation depends directly on the material EM properties, underscoring the need for reliable retrieval of them.

\subsection{PRISM Workflow: From Measurements to Retrieved Material EM Properties}

The PRISM workflow is implemented as a sequence of retrieval decisions. First, the user defines the retrieval granularity. Dense-site measurements may support object- or surface-level retrieval of material EM properties. Large-scale radio network planning usually requires class-dependent or regionally adapted material EM properties, because determining accurate material EM properties for every building facade and indoor structure at country-wide scale is generally infeasible. 

Second, PRISM initializes the material EM properties. Initial values may come from laboratory measurements, ITU-R values, building type, construction year, facade category, land-use information, remote sensing, or sparse measurement campaigns. These values are used as material-class priors. In practice, each parameter should be assigned an admissible range or regularization strength before optimization, so that the retrieval process cannot compensate for geometry or node-configuration errors by producing physically inconsistent material EM properties.

Third, PRISM selects the measurement-association level according to the available channel measurements. When path-resolved CIR or CTF measurements
are available, PRISM performs MPC-level retrieval. In this case, the measured channel is first decomposed into MPCs using delay-angle estimation methods, such as SAGE or MUSIC. RT is then executed on the maintained Geo-EM model to generate candidate paths, interaction points, and materials in contact. A measured MPC is associated with a simulated path or interaction surface only when its delay, angular descriptors, and power are compatible with the measurement resolution and extraction uncertainty. This mode supports path-level or surface-level material EM-property retrieval when the measurement data contain sufficient multipath information.

When only link-level measurements are available, PRISM performs power-level retrieval instead of MPC-level retrieval. Typical examples include received power, RSRP, or other UE-side link-quality measurements collected over multiple snapshots or locations. In this setting, PRISM compares the measured link-level power with the RT-generated power under candidate material EM properties and updates the material EM properties by reducing the measured-simulated mismatch over the available snapshots. 

Fourth, PRISM updates the selected material EM properties under physical and material-class constraints. Parameters with stronger measurement support, such as the scattering coefficient or effective surface roughness for surfaces with clear evidence of scattering, can be adjusted more flexibly. Parameters with weak observability should remain close to their material-class priors. The update
is accepted only when it consistently reduces the measured-simulated mismatch on validation links or snapshots and keeps the retrieved material EM properties within physically admissible ranges. This prevents PRISM from absorbing errors that should instead be attributed to Geo-EM model inconsistency or operational node-configuration uncertainty.

Finally, PRISM diagnoses residual errors before handing over its output. If residuals are reduced consistently across validation links or snapshots, the material EM property update can be retained. If residuals remain localized around changed structures, GEMI should be checked. If residuals correlate with serving-node ambiguity or antenna inconsistency, BEACON should be checked. This rule prevents PRISM from absorbing errors that belong to other HyperRT-maintained objects.

\subsection{Multi-Band Material EM Property Instantiation}

\begin{table*}[t]
\centering
\caption{Propagation characteristics across frequency bands for multi-band RCDTs. ``Scattering sensitivity'' indicates how strongly fine-scale surface structure impacts channel behavior. }
\label{tab:multispec}
\begin{tabular}{lcccc}
\toprule
\textbf{Band} 
& \textbf{Dominant Mechanisms} 
& \textbf{Penetration} 
& \textbf{Scattering Sensitivity} 
& \textbf{Modeling Challenge} \\
\midrule
Sub-6 GHz 
& Reflection, Diffraction, Penetration 
& High 
& Low 
& Terrain/building diffraction \\
mmWave 
& Reflection, Blockage 
& Medium 
& Medium 
& Angular fidelity \\
THz 
& Reflection, Absorption 
& Very Low 
& High 
& Dispersion/absorption \\
Optical/VL 
& Optical Reflection/Scattering 
& None 
& Very High 
& BRDF/optical physics \\
\bottomrule
\end{tabular}
\end{table*}

\begin{table*}[!t]
\centering
\caption{Retrieved Material EM Properties of Representative Materials Across Multiple Frequency Bands, Originally from \cite{86}}
\label{tab:band_params}
\scriptsize
\renewcommand{\arraystretch}{1.1}
\setlength{\tabcolsep}{7pt}
\begin{tabular}{c|cccc|cccc|c|ccc|ccc|c}
\hline
\multicolumn{1}{c|}{}
& \multicolumn{4}{c|}{mmWave Band}
& \multicolumn{4}{c|}{Laser Band}
& \multicolumn{8}{c}{VL Band} \\
\hline
\multirow{2}{*}{Material}
& \multirow{2}{*}{$|\varepsilon_r|$}
& \multirow{2}{*}{$b$}
& \multirow{2}{*}{$S$}
& \multirow{2}{*}{$\alpha_R$}
& \multirow{2}{*}{$\beta$}
& \multirow{2}{*}{$|\varepsilon_r|$}
& \multirow{2}{*}{$\rho$}
& \multirow{2}{*}{$w$}
& \multirow{2}{*}{$\beta$}
& \multicolumn{3}{c|}{$|\varepsilon_r|$}
& \multicolumn{3}{c|}{$\rho$}
& \multirow{2}{*}{$w$} \\
\cline{11-16}
& & & & & & & & & & R & G & B & R & G & B \\
\hline
Metal    & $10^3$ & 0.86  & 0.20 & 28.09 & 0.144 & 1.384 & 0.647 & 1 & 0.094 & 1.691 & 1.647 & 1.600 & 0.816 & 0.775 & 0.467 & 1 \\
Glass    & 40.16  & -9.25 & 0.11 & 31.01 & 0.113 & 1.442 & 0.454 & 1 & 0.098 & 1.090 & 1.096 & 1.188 & 0.001 & 0.001 & 0.002 & 1 \\
Road     & 1.45   & -0.3  & 0.3  & 25.05 & 0.531 & 1.173 & 0.418 & 1 & 0.571 & 1.424 & 1.467 & 1.636 & 0.018 & 0.017 & 0.006 & 1 \\
Building & 18.92  & 2.25  & 0.29 & 26.71 & 0.160 & 1.295 & 0.703 & 1 & 0.218 & 1.891 & 1.720 & 1.606 & 0.272 & 0.256 & 0.285 & 1 \\
Plastic  & 2.55   & 0.35  & 0.26 & 28.44 & 0.232 & 1.316 & 0.018 & 1 & 0.199 & 1.892 & 1.708 & 1.811 & 0.006 & 0.006 & 0.005 & 1 \\
\hline
\end{tabular}
\end{table*}

Multi-band RCDTs use a shared geometry but band-specific material EM property models. At sub-6~GHz, reflection, diffraction, and penetration are dominant mechanisms, and the modeling challenge lies in terrain and building diffraction. At mmWave, reflection and blockage become more prominent, so angular fidelity and surface-related scattering parameters become more important. At THz, reflection and absorption dominate, with stronger sensitivity to dispersion, absorption, and surface microstructure. At optical frequencies, penetration is generally absent, and optical reflection or scattering is commonly described using the Bidirectional Reflectance Distribution Function (BRDF) or Bidirectional Scattering Distribution Function (BSDF) formulations \cite{MontesSoldado2012BRDF, BSDF}.

Operationally, PRISM should not reuse one material parameter set across all frequency bands. The recommended procedure is to keep the Geo-EM model fixed, select the interaction law for the target band, define the corresponding material parameter vector, initialize band-specific priors, and then run MPC labeling and physics-constrained retrieval using measurements from that band. In the mmWave band, representative parameters include $\varepsilon_r$, loss tangent, $b$, $S$, and $\alpha_R$, where $\varepsilon_r$ and loss tangent characterize permittivity and conductivity behavior, $b$ is the frequency dependent coefficients \cite{86}, and $S$ and $\alpha_R$ describe the directional scattering model \cite{scattering}. In the laser band, parameters such as $\beta$, $\varepsilon_r$, $\rho$, and $w$ represent the multilayer weighting factor, the effective permittivity-related term, the albedo, and the effective roughness in a BRDF-based formulation \cite{MontesSoldado2012BRDF}. In the visible-light band, $|\varepsilon_r|$ and $\rho$ can be specified separately for red, green, and blue channels to capture channel-dependent optical responses. Table~\ref{tab:multispec} first summarizes the key propagation characteristics across representative frequency regimes, highlighting the distinct physical mechanisms involved in each band. Building on this band-level view, Table~\ref{tab:band_params} further lists representative material surfaces and the corresponding retrieved parameters for the mmWave, laser, and visible-light (VL) bands.

\section{BEACON: Base-station and Emitter Alignment, Calibration, and Operational Node estimation}
\label{sec:beacon}
While PRISM focuses on retrieving physically consistent material EM properties, accurate channel modeling in RCDTs also depends on precise knowledge of BS and emitter configurations. In practical deployments, available BS/emitter records are often outdated, incomplete, spatially inaccurate, or inaccessible, which limits their use in site-specific channel generation. Nevertheless, direct localization still leaves tens-of-meters uncertainty, which is insufficient for site-specific RT calculation. To address this issue, the BEACON (https://www.wista.global/hyperrt/beacon) maintained object is the operational node configuration, including the BS/emitter location and antenna parameters needed by subsequent RT channel generation.

\subsection{Inputs and Outputs of BEACON}

BEACON receives four categories of inputs. (i) The RT-ready Geo-EM model with PRISM-updated material EM properties. (ii) UE-side measurements. In the validation setting of the original BEACON implementation, these include timing advance (TA), reference signal received power (RSRP), reference signal received quality (RSRQ), SINR, beam index, PCI, and UE geographical coordinates. (iii) Prior BS/emitter information, including the candidate BS/emitter set, available deployment records, and the available antenna radiation pattern or manufacturer specification. (iv) Antenna patterns for  BS/emitter and UE.

The output of BEACON is a BS/emitter configuration that can be passed to HEART. It includes a selected or estimated BS/emitter location, a confidence indicator derived from the posterior distribution, calibrated antenna parameters such as azimuth orientation and downtilt, and a refresh decision indicating whether the current configuration can be retained or requires re-association or recalibration. 

\begin{figure*}[t]
\centering
\includegraphics[width=1.95\columnwidth]{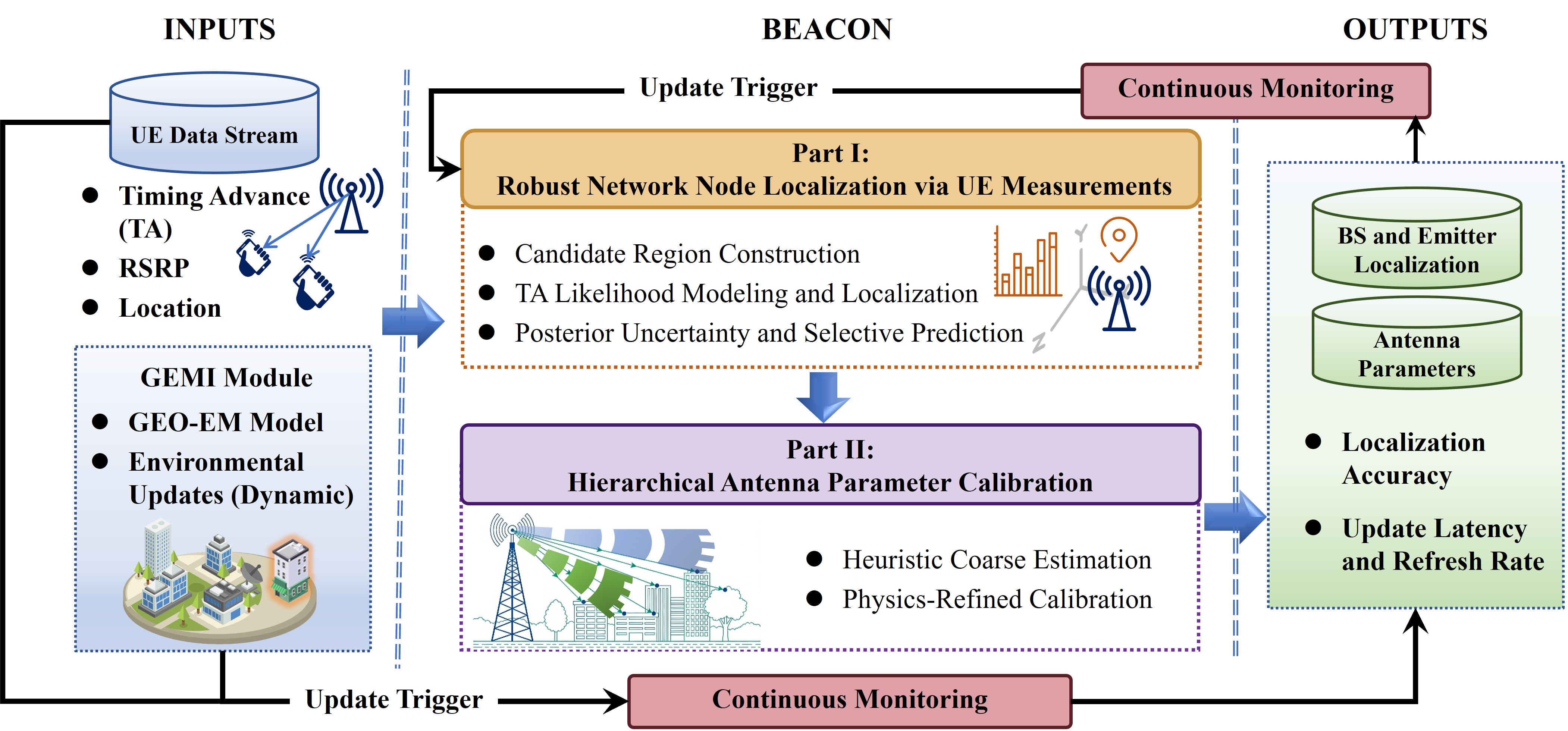}
\caption{BS and emitter alignment and calibration framework driven by GEMI inputs and periodic UE measurements for continuous HyperRT operation.}
\end{figure*}

\subsection{Technical Principle: Candidate-Constrained Localization and Hierarchical Calibration}

The first technical principle of BEACON is candidate-constrained serving-node localization \cite{80}. UE-side measurements alone usually provide limited observability because practical measurements are quantized, spatially biased, and affected by multipath and blockage. BEACON combines UE-side measurements with a candidate set of BS/emitters and uses TA as a coarse distance estimate.

For the $i$-th UE measurement, let $k^{(i)}$ denote the reported TA index, $d_{\mathrm{TA}}$ denote the one-way distance represented by one TA step, $\mathbf{x}_{\mathrm{UE}}^{(i)}$ denote the UE position, and $\sigma^{(i)}$ denote the distance-related uncertainty. The relaxed one-way distance upper bound for the $i$-th UE measurement, denoted by $d_{\mathrm{lim}}^{(i)}$, is written as
\begin{equation}
d_{\mathrm{lim}}^{(i)}=
\left(k^{(i)}+1\right)d_{\mathrm{TA}}+3\sigma^{(i)}.
\label{eq:beacon_ta_limit}
\end{equation}
The feasible region for BS/emitter hypotheses is defined as
\begin{equation}
\mathcal{X}_{f}=
\left\{
\mathbf{x}\ \middle|\ 
\left\|\mathbf{x}-\mathbf{x}_{\mathrm{UE}}^{(i)}\right\|
\leq d_{\mathrm{lim}}^{(i)},\ \forall i
\right\}.
\label{eq:beacon_feasible_region}
\end{equation}
where $\mathcal{X}_f$ denotes the TA-compatible feasible region and $\mathbf{x}$ is a candidate BS/emitter position.
This step removes physically incompatible candidates before probabilistic scoring.

If the nominal distance of the $q$-th TA bin is
\begin{equation}
s_q = qd_{\mathrm{TA}},
\qquad q=0,\ldots,N_{\mathrm{TA}},
\label{eq:ta_nominal_distance}
\end{equation}
the quantization function maps a continuous distance $s$ into its nearest TA bin:
\begin{equation}
\mathcal{Q}(s)=s_q,
\qquad
s\in[e_q,e_{q+1}),
\quad q=0,\ldots,N_{\mathrm{TA}},
\label{eq:ta_quantization}
\end{equation}
where the bin edges $e_q$ are
\begin{equation}
e_q =
\begin{cases}
0, & q=0,\\[2pt]
\left(q-\dfrac{1}{2}\right)d_{\mathrm{TA}},
& q=1,\ldots,N_{\mathrm{TA}}-1,\\[4pt]
\infty, & q=N_{\mathrm{TA}},
\end{cases}
\label{eq:ta_bin_edges}
\end{equation}
where $e_q$ denotes the boundary of the $q$-th TA bin and $N_{TA}$ is the maximum TA-bin index considered in the quantized TA model. The posterior distribution of the BS/emitter location is then obtained through Bayes' rule:
\begin{equation}
p\left(\mathbf{x}_{\mathrm{BS}}\mid \mathbf{q};\hat{\mathbf{X}}_{\mathrm{UE}}\right)
=
\frac{
p\left(\mathbf{q}\mid \mathbf{x}_{\mathrm{BS}};\hat{\mathbf{X}}_{\mathrm{UE}}\right)
f_{\mathrm{BS}}\left(\mathbf{x}_{\mathrm{BS}}\right)}
{p(\mathbf{q})},
\label{eq:beacon_posterior}
\end{equation}
where $\mathbf{x}_{\mathrm{BS}}$ denotes the unknown BS/emitter position, $\mathbf{q}$ denotes the observed TA indices, $\hat{\mathbf{X}}_{\mathrm{UE}}$ denotes the available UE position information, $p(\mathbf{q}\mid \mathbf{x}_{\mathrm{BS}};\hat{\mathbf{X}}_{\mathrm{UE}})$ is the likelihood of observing the TA indices under a candidate BS/emitter position, $f_{\mathrm{BS}}$ denotes the prior over feasible BS/emitter hypotheses, and $p(\mathbf{q})$ is the normalizing evidence term. In implementation, the final BS/emitter position is selected from the feasible candidate set by a maximum a posteriori (MAP) estimate:
\begin{equation}
\mathbf{x}_{\mathrm{BS}}^{\star}
=
\arg\max_{\mathbf{x}_{\mathrm{BS}}\in \mathcal{X}_{f}\cap\mathcal{C}_{\mathrm{BS}}}
p\left(\mathbf{x}_{\mathrm{BS}}\mid \mathbf{q};\hat{\mathbf{X}}_{\mathrm{UE}}\right),
\label{eq:beacon_map}
\end{equation}
where $\mathcal{C}_{\mathrm{BS}}$ is the candidate BS/emitter set.

The second technical principle is selective prediction through posterior uncertainty. BEACON should not force a precise location estimate when the posterior distribution remains spatially diffuse. Let $p_c$ denote the posterior probability of the $c$-th candidate grid point or candidate BS/emitter location, and let $x_{\mathrm{BS},j}^{(c)}$ denote its coordinate in the $j$-th spatial dimension. The posterior mean and standard deviation are
\begin{equation}
\mu_j=\sum_{c}p_c x_{\mathrm{BS},j}^{(c)},
\label{eq:beacon_post_mean}
\end{equation}
\begin{equation}
\sigma_{\mathrm{post},j}
=
\sqrt{
\sum_{c}p_c
\left(x_{\mathrm{BS},j}^{(c)}-\mu_j\right)^2
}.
\label{eq:beacon_post_std}
\end{equation}
The uncertainty can be summarized by the maximum component-wise standard deviation,
\begin{equation}
u_{\mathrm{post}}=\max_j \sigma_{\mathrm{post},j}.
\label{eq:beacon_uncertainty}
\end{equation}
This confidence indicator is used to determine whether the inferred BS/emitter configuration is sufficiently reliable for downstream RT computation or whether additional measurements, re-association, or manual confirmation are required.

After the BS/emitter location is inferred, BEACON calibrates antenna parameters through a hierarchical strategy. The coarse stage performs a global search over antenna orientation using a simplified propagation representation. This representation retains dominant mechanisms such as direct path, transmission, and single diffraction. Starting from the available antenna radiation pattern or manufacturer specification, azimuth orientation and downtilt are adjusted to reduce the mismatch between predicted and measured received power.

The refined stage then activates a higher-fidelity propagation model while keeping the Geo-EM model fixed. Reflection, directional scattering, and multi-order diffraction mechanisms are included. Let $\boldsymbol{\theta}$ denote the antenna parameter vector, such as azimuth, downtilt, and gain-related descriptors. The optimal antenna parameter vector in the refined calibration, denoted by $\boldsymbol{\theta}^{\star}$, is obtained by solving
\begin{equation}
\boldsymbol{\theta}^{\star}
=
\arg\min_{\boldsymbol{\theta}}
\sum_{i\in\mathcal{I}}
\left(
P_i^{\mathrm{sim}}(\boldsymbol{\theta})-
P_i^{\mathrm{meas}}
\right)^2,
\label{eq:beacon_antenna_calibration}
\end{equation}
where $\mathcal{I}$ is the set of UE observations used for antenna calibration, and $P_i^{\mathrm{sim}}$ and $P_i^{\mathrm{meas}}$ denote simulated and measured received power at the $i$-th UE observation. The coarse stage reduces the orientation search region, and the refined stage uses the higher-fidelity RT comparison only where it is computationally justified.

\subsection{BEACON Workflow: From UE Measurements to Operational Node Configuration}

\begin{algorithm}[t]
\caption{BEACON workflow for BS/emitter configuration inference}
\label{alg:beacon}
\begin{algorithmic}[1]
\Require RT-ready Geo-EM model, material EM properties, UE-side measurements, candidate BS/emitter set, available antenna radiation pattern
\Ensure BS/emitter location estimate, calibrated antenna parameters, and refresh decision

\State Align UE-side measurements with UE geographical coordinates and candidate BS/emitter records
\State Construct the TA-compatible feasible region using \eqref{eq:beacon_ta_limit} and \eqref{eq:beacon_feasible_region}
\State Evaluate the posterior distribution of feasible BS/emitter candidates using \eqref{eq:beacon_posterior}
\State Select the MAP BS/emitter candidate using \eqref{eq:beacon_map}
\State Compute the posterior uncertainty using \eqref{eq:beacon_post_mean}--\eqref{eq:beacon_uncertainty}
\State If the posterior is not sufficiently concentrated, retain the uncertainty flag and request more evidence or re-association
\State Perform heuristic coarse estimation of antenna orientation with dominant propagation mechanisms
\State Perform physics-refined antenna calibration using \eqref{eq:beacon_antenna_calibration}
\State Export the calibrated BS/emitter configuration to HEART
\State Monitor geometry updates and UE-side residuals to decide whether re-association or recalibration is required
\end{algorithmic}
\end{algorithm}

Algorithm~\ref{alg:beacon} summarizes the BEACON workflow. The first implementation step is data alignment. UE-side measurements should be grouped by timestamp, UE coordinate, serving-cell indicator, and radio configuration. In the original validation setting, TA supplies the distance-related constraint, PCI and beam index help identify serving-cell and beam association, and RSRP, RSRQ, and SINR provide link-level evidence for later antenna parameter calibration.

The second step is candidate reduction. Equations~\eqref{eq:beacon_ta_limit} and \eqref{eq:beacon_feasible_region} are used to exclude candidates that are incompatible with the TA-constrained UE observations. This step is important because the same UE-side measurement pattern may be explained by multiple nearby sectors or emitters in dense deployments. Candidate reduction limits the following posterior evaluation to physically plausible hypotheses.

The third step is posterior scoring and selective prediction. BEACON computes the posterior distribution over the set of feasible candidates and selects the MAP estimate. A concentrated posterior indicates that the UE-side measurements and candidate BS/emitter set support a stable association. A diffuse posterior indicates serving-node ambiguity, insufficient UE-side evidence, or a mismatch between the maintained Geo-EM model and the actual propagation environment. In this case, BEACON should not silently pass a confident location to HEART.

The fourth step is the calibration of hierarchical antenna parameters. After a plausible BS/emitter coordinate is obtained, BEACON first searches for the antenna orientation using a simplified propagation model. This coarse step is used for tractability. The refined step then uses higher-fidelity propagation computation, including reflection, directional scattering, and multi-order diffraction, and minimizes the measured-simulated received-power mismatch in \eqref{eq:beacon_antenna_calibration}.

The final step is handover and monitoring. The calibrated BS/emitter configuration is passed to HEART together with the Geo-EM model and material EM properties. Subsequent UE-side measurements are not only validation samples; they are operational evidence for maintaining the configuration. If the serving-cell association changes, if PCI or beam-index evidence becomes inconsistent with the maintained configuration, or if the received-power residual remains persistent after material EM properties and geometry are fixed, BEACON will need to trigger re-association or recalibration.

BEACON maintains antenna parameter consistency through two sources of operational evidence. The first source is the geometry update. When GEMI detects changes in building geometry, newly introduced obstacles, or significant map revisions, the propagation paths associated with a BS/emitter may change even if the BS/emitter itself has not moved. In this case, antenna parameter recalibration should be considered. The second source is periodic UE-side observation. The recalibration trigger is defined by comparing the aggregated discrepancy $\varepsilon_t$ with a predefined tolerance threshold $\tau$:
\begin{equation}
\varepsilon_t>\tau.
\label{eq:beacon_residual_trigger}
\end{equation}
This trigger prevents unnecessary short-term updates.

\subsection{Experimental Validation of BEACON with Commercial UE Measurements}

This experiment evaluates the current practical stage of BEACON, where prior-assisted inference is used to improve localization robustness under limited UE-side observability. Table~\ref{tab:beacon_measurement} summarizes the device configuration and representative measurement snapshot used for validation. Field measurements were conducted at three representative locations in Beijing: 
(i) a park area dominated by vegetation and irregular scattering,
(ii) an open river surface and adjacent parking area with relatively clean propagation conditions, and 
(iii) a mixed river–building scenario with stronger multipath complexity.
For each scenario, BEACON performed BS and emitter configuration inference using UE-side measurements and a candidate set.

\begin{table}[!t]
\centering
\caption{Measurement Configuration and Representative UE Snapshot for BEACON Validation}
\label{tab:beacon_measurement}
\renewcommand{\arraystretch}{1.1}
\setlength{\tabcolsep}{4pt}
\begin{tabular}{lc}
\hline
\textbf{Category} & \textbf{Value} \\
\hline
Operating mode & 5G NR (TDD) \\
ARFCN & 627264 \\
PCI & 198 \\
Beam index & 3 \\
RSRP & -71.6 dBm \\
RSRQ & -10.4 dB \\
SINR & 30.6 dB \\
UE coordinate (lon, lat) & (116.28583, 39.98662) \\
\hline
\end{tabular}
\end{table}

The resulting localization accuracy and runtime are summarized in Table~\ref{tab:beacon_env}.
In the open river and parking scenario, BEACON achieved a spatial deviation of 20~m with a runtime of 7~s, benefiting from reduced multipath ambiguity.
In the mixed river-building scenario, the spatial deviation of the localization increased to 39~m with a runtime of 16~s due to more complex reflection structures and a larger feasible search domain.
In the park scenario, where vegetation and irregular scattering dominate, the spatial deviation of the localization reached 52~m with a runtime of 9~s. 

\begin{table}[t]
\centering
\caption{BEACON Performance Across Different Urban Scenarios}
\label{tab:beacon_env}
\begin{tabular}{p{2.6cm}ccc}
\hline
Scenarios & Deviation (m) & Runtime (s) & BS Selection\\
\hline
Park (vegetation) & 52 & 9 & Correct \\
River + Parking (open) & 20 & 7 & Correct\\
River + Buildings (mixed) & 39 & 16 & Correct\\
\hline
\end{tabular}
\end{table}

In these cases, BEACON successfully recovered the ground-truth location of the serving BS from UE-side measurements. The variation in accuracy primarily reflects differences in environmental multipath complexity and demonstrates robust localization performance under realistic propagation uncertainty. Compared with the existing results in \cite{80}, the localization deviation is reduced from about 47 m to around 20 m. Although this accuracy is still insufficient for direct use in RT calculation, it demonstrates a clear path toward higher-precision localization as the inference model and measurement richness continue to improve.

\section{HEART: Hybrid Engine for AI-enhanced RT}
\label{sec:heart}

HEART is the runtime execution module of HyperRT. HEART generates multipath propagation channels under explicit runtime and refresh requirements. In HyperRT, HEART must provide efficient-fidelity propagation computation while preserving geometric consistency and multipath interpretability as the maintained RCDT state evolves.

\subsection{Inputs and Outputs of HEART}

HEART receives four types of inputs. The first is the RT-ready Geo-EM model with PRISM-updated material EM properties. The second is the operational node configuration inferred by BEACON. The third is the channel generation requirement, including the target link set or spatial grid, frequency points, output resolution, and refresh timescale. And the fourth is the antenna patterns for both Tx and Rx.

The output of HEART is an RT-based RC representation aligned with the current RCDT state. Depending on the task, the output may be a multipath channel for a link, a channel map over a spatial grid, a low-resolution (LR) representation later converted into a high-resolution (HR) representation, or a structured set of path-level channel quantities passed to the output layer. HEART also provides runtime evidence for operational control: when the requested refresh timescale cannot be met under the selected fidelity setting, the workflow should reduce unnecessary computation, adjust the spatial resolution, or invoke AI-assisted acceleration only under validated conditions.

\subsection{Technical Principle: Efficient-Fidelity Propagation Computation}

\begin{figure*}[!t]
\centering
\includegraphics[width=1.95\columnwidth]{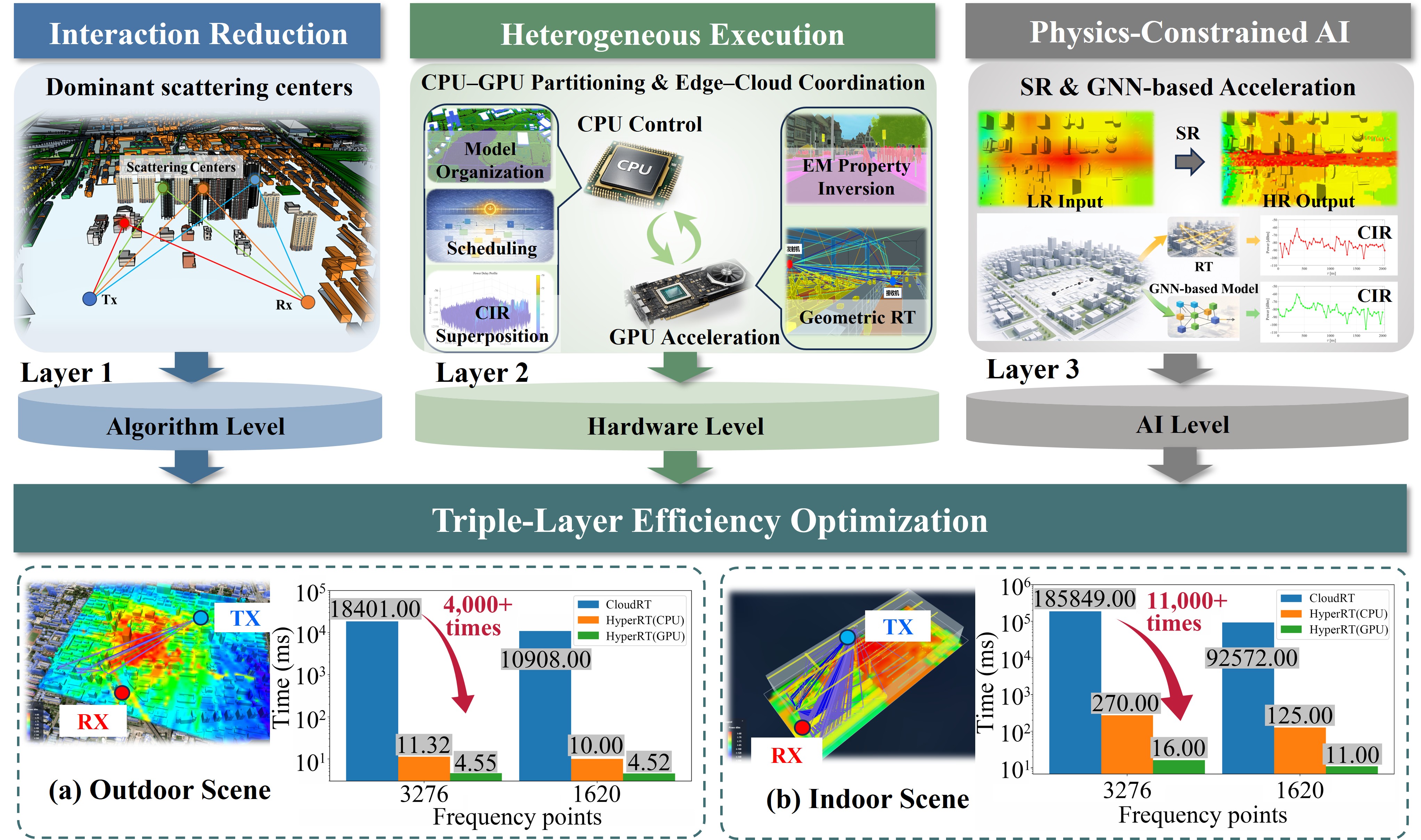}
\caption{Representative acceleration outcomes in HyperRT deployments.}
\label{fig:acceleration_result}
\end{figure*}

The technical principle of HEART is to reduce the amount of expensive RT computation without breaking the physical correspondence between the channel and the maintained RCDT objects. As illustrated in Fig.~\ref{fig:acceleration_result}, the original HEART design implements this principle through three complementary layers: an algorithm layer for workload reduction, a computing layer for execution orchestration, and an AI layer for learning-based acceleration.

The algorithm layer addresses excessive RT workload. Its purpose is to ``do less work'', not simply to execute the same ray interactions faster \cite{53}. This design relies on the empirical sparsity of dominant EM scattering: in practical propagation environments, only a limited set of scattering centers contributes significantly to the observed MPCs, while many fine geometric details contribute little to the received power \cite{object}. Sparse-representation-based techniques, such as CLEAN-style iterative extraction \cite{CLEAN}, can identify dominant scattering centers from measured or simulated channel data. Once these centers are identified, HEART prioritizes EM calculations around dominant centers and replaces low-contribution scattering rays by statistical parameters when this approximation does not remove the principal multipath characteristics required by the target task.

The computing layer addresses inefficient allocation of computational resources. HEART assigns tasks according to control-flow complexity, memory-access pattern, and parallelism structure. Tasks with strong sequential dependence or intensive control logic, such as Geo-EM model organization and scheduling, are assigned to CPUs. Computationally intensive and highly parallel operations, including geometric RT and other large-scale EM computations, are offloaded to GPUs. In edge--cloud deployment, computationally intensive tasks such as Geo-EM model reconstruction and city-scale background evaluation are assigned to the cloud, while latency-sensitive propagation updates are executed at the edge. This division improves resource utilization and helps maintain a stable refresh cadence.

The AI layer addresses runtime reduction for HR channel updating. HEART uses super-resolution (SR) reconstruction when dense spatial grids or HR channel maps are required. In this setting, HEART first generates LR channel representations using RT, then applies SR models trained on offline-generated LR/HR channel pairs. This reduces the required RT sampling density while maintaining spatial continuity and dominant multipath characteristics. HEART also uses graph neural networks (GNNs) to model structural relationships in the propagation environment. Since propagation interactions are tied to geometry, the Geo-EM model can be represented as a graph whose nodes correspond to objects or surfaces and whose edges represent potential propagation interactions. GNN-based acceleration then estimates selected propagation responses that would otherwise require extensive high-order reflection calculation.

\subsection{HEART Workflow: From Updated RCDT State to Channel Refresh}

Algorithm~\ref{alg:heart} summarizes how to instantiate HEART in an operational RCDT. The workflow starts with a channel generation requirement, as the required refresh timescale and output resolution determine which acceleration mechanisms are appropriate.

\begin{algorithm}[t]
\caption{HEART workflow for efficient-fidelity propagation computation}
\label{alg:heart}
\begin{algorithmic}[1]
\Require RT-ready Geo-EM model, material EM properties, antenna patterns, BS/emitter configuration, channel generation requirement
\Ensure RT-based RC representation satisfying the target runtime and fidelity setting

\State Define the target link set or spatial grid, frequency points, output resolution, and refresh timescale
\State Load the updated Geo-EM model, material EM properties, antenna patterns, and BS/emitter configuration
\State Select the computation mode according to the target refresh timescale and fidelity requirement
\State Apply the algorithm layer to reduce unnecessary ray--mesh intersection evaluations
\State Allocate control-intensive tasks to CPUs and highly parallel RT computations to GPUs
\State In edge--cloud deployment, assign background evaluation to the cloud and latency-sensitive updates to the edge
\State If HR channel updating is required, generate LR channel representations and apply SR reconstruction under validation
\State If selected high-order interactions dominate runtime, apply GNN-based acceleration under geometric constraints
\State Periodically compare accelerated outputs with RT-based recomputation
\State If the deviation exceeds the predefined threshold, trigger physics-based refresh
\State Export the channel representation to the RCDT output layer
\end{algorithmic}
\end{algorithm}

The first implementation decision is the refresh target. For a single link, HEART can focus on the active Tx/Rx or BS/UE configuration, as well as the required frequency points. For a spatial grid, HEART will need to determine whether the output is needed at LR or HR. For a mobility or sensing-coupled task, the refresh target also includes the required update cadence. Without this decision, the engine cannot determine whether full RT, reduced RT, LR-to-HR reconstruction, or surrogate-assisted computation is appropriate.

The second decision is workload reduction. HEART should preserve the propagation structures that dominate the requested output and remove computations that do not materially affect that output. Dominant scattering centers and adaptive ray density control are therefore tied to the task. A beam-management task may require angular and path-level consistency around the serving direction, while a coverage-map task may tolerate coarser detail in regions with weak contribution. The workload reduction step should therefore be applied together with the target output, not as a fixed global simplification.

The third decision is execution allocation. CPU--GPU partitioning is not a cosmetic implementation detail; it determines whether the selected RT workload can be refreshed at the required cadence. Control-heavy tasks remain on CPUs, while massively parallel operations are moved to GPUs. In edge--cloud execution, HEART should keep time-critical propagation updates close to the operational site and assign resource-heavy background computations to the cloud.

The fourth decision is AI-assisted acceleration. SR reconstruction is appropriate when dense HR channel outputs are needed, but full high-density RT sampling would violate the runtime constraint. GNN-based acceleration is appropriate when structured geometry--propagation relationships can be learned from the Geo-EM model and used to estimate selected high-cost propagation responses.

\subsection{Computational Runtime Analysis}

In this tutorial, runtime refers to the time required to execute a computational module or update the pipeline. By contrast, refresh timescale refers to how often a given component is expected to be updated in operation.
For operational RCDTs, runtime reduction must be interpreted relative to explicit computational time and refresh cadence requirements. 
In practice, RCDTs impose three representative runtime scales:

\begin{itemize}
    \item \textbf{Sub-second refresh} (10--1000 ms): required for beam tracking, vehicular mobility, and sensing-coupled updates;
    \item \textbf{Second-level refresh} (1--10 s): sufficient for slow evolution of propagation environment or periodic monitoring;
    \item \textbf{Minute-level baseline update}: suitable for geometry or material EM property recalibration.
\end{itemize}

HyperRT meets these targets through the combined use of multi-resolution modeling and selective refresh across three efficiency layers.
At the algorithmic layer, geometry-based pruning and adaptive ray density control reduce the number of computationally intensive interactions.
At the heterogeneous computing layer, CPU--GPU partitioning ensures that massively parallel operations are offloaded efficiently while control-intensive tasks remain on CPUs. 
At the physics-aware AI layer, SR and local surrogate inference reduce the need for dense full-physics recomputation.

To make the discussion concrete, Table~\ref{tab:eucap_runtime} reports representative wall-clock runtime under identical settings, showing that the main gains arise from combining pruning and partitioning with a GPU-friendly execution path, while parallelization alone provides only limited improvement \cite{GuanHyperRT2026}.

\begin{table}[t]
\centering
\caption{Representative runtime comparison between a throughput-oriented RT baseline (CloudRT) and HyperRT under identical settings \cite{GuanHyperRT2026}.}
\label{tab:eucap_runtime}
\begin{tabular}{lccccc}
\toprule
\multirow{2}{*}{\textbf{Propagation Environment}} & \multirow{2}{*}{\textbf{Freq.}} & \multicolumn{2}{c}{\textbf{HyperRT [ms]}} & \multirow{2}{*}{\textbf{CloudRT [ms]}} \\
\cmidrule(lr){3-4}
& \textbf{points} & \textbf{CPU} & \textbf{GPU} & \\
\midrule
Outdoor ($\sim$1~km$^2$) & 3\,276 & 11.32 & 4.55 & 18\,401 \\
Outdoor ($\sim$1~km$^2$) & 1\,620 & 10.00 & 4.52 & 10\,908 \\
Indoor ($\sim$14\,400~m$^2$) & 3\,276 & 270.00 & 16.00 & 185\,849 \\
Indoor ($\sim$14\,400~m$^2$) & 1\,620 & 125.00 & 11.00 & 92\,572 \\
\bottomrule
\end{tabular}
\end{table}

When combined, these mechanisms significantly reduce the computational runtime required for channel updates without relying on brute-force ray enumeration.
Table~\ref{tab:eucap_runtime} reports the runtimes of HyperRT and CloudRT under identical settings across representative outdoor and indoor deployments. At 3\,276 frequency points, HyperRT reduces the runtime from 18\,401~ms to 4.55~ms in the outdoor deployment scenario and from 185\,849~ms to 16.00~ms in the indoor deployment scenario, corresponding to reductions of about 99.98\% and 99.99\%, respectively. HyperRT already provides a substantial reduction in CPU runtime, while GPU execution further compresses update time in both outdoor and indoor deployments.

Importantly, runtime improvements are achieved without relaxing geometric consistency or multipath interpretability. 
Site-specific fidelity is preserved by maintaining full-physics recomputation as a periodic reference and safety mechanism.

\section{RCDT Output Structuring: Multi-Dimensional, Object-Linked Channel Representation}
\label{sec:output}
An RCDT is defined by propagation accuracy and by the extent to which its outputs remain structurally aligned with the propagation environment it represents. This alignment involves two aspects. On the one hand, the channel outputs should preserve the correspondence with the channel input, including the geometry, material EM properties, and BS and emitter configurations. On the other hand, it should be able to describe the propagation channel from different dimensions, including amplitude, phase, delay, angle, frequency, and polarization. Therefore, the output side of the RCDT should adopt a structured propagation representation that goes beyond anonymous channel coefficients.

In conventional RT calculation, the final output is typically a CIR or CTF formed by the superposition of MPCs. 
Although this form can achieve high numerical accuracy, it usually compresses the propagation response into aggregated coefficients. As a result, explicitly preserving the correspondence between signal components, propagation parameters, and interacting objects becomes difficult.
For RCDT operation, this missing correspondence constitutes a structural limitation, especially when the geometry is updated, material EM properties are refined, or the BS and emitter configurations change.

This section formalizes the organization of channel outputs in HyperRT to preserve object consistency and multi-dimensional features. Beyond conventional signal parameters, each valid path preserves a complete interaction record, including the coordinates of the collision point, the intersected facets, and the corresponding objects along the propagation trajectory. In this way, the output can be written not only in aggregate signal form, but also as a structured set that retains multi-dimensional propagation features of MPCs. Accordingly, the output can be represented as
\[
\left\{(a_k,\phi_k,\tau_k,\Omega_k,\mathbf{P}_k,\mathcal{G}_k)\right\}_{k=1}^{N_p},
\]
where $\alpha_k$ denotes the path amplitude, $\phi_k$ denotes the phase information, $\tau_k$ denotes delay, $\Omega_k$ denotes the spatial angle parameters, $\mathbf{P}_k$ denotes the polarization response,  $\mathcal{G}_k$ denotes the ordered geometric interaction (including the collision point coordinates, intersected facets, and corresponding objects) associated with the $k^{th}$ propagation (multi-)path. This representation preserves both propagation structure and object-level correspondence, thereby providing the basis for output consistency throughout the RCDT pipeline.

\subsection{Background--Dynamic Decomposition as Structural Separation}

From the input side, channel state is determined by both persistent static structures, such as buildings, terrain, and infrastructure, and time-varying dynamic objects, such as vehicles, UAVs, and temporary blockages \cite{65}. This distinction should also be preserved in the channel outputs, so that the response remains aligned with the propagation environment.

Accordingly, the CTF is decomposed as
\begin{equation}
H(t,f) = H_{\mathrm{bg}}(t,f) + H_{\mathrm{dyn}}(t,f),
\end{equation}
where $H_{\mathrm{bg}}$ represents contributions associated with static structures, and $H_{\mathrm{dyn}}$ represents contributions involving dynamic objects.

Here, $H_{\mathrm{dyn}}$ includes more than reflections or scattering events produced by dynamic objects alone. It also contains mixed interaction chains in which static structures and dynamic objects jointly contribute to the same MPC. For example, a signal may first reflect from a building façade and then from a moving vehicle, or vice versa. In this way, the decomposition preserves the coupling between persistent geometry and transient objects within the propagation process. 

As a result, changes associated with dynamic objects are reflected in the corresponding interaction chains, while the background contribution remains unchanged. 

\subsection{Object-Linked Multipath Attribution}

Background-dynamic decomposition organizes the channel outputs at the component level. On this basis, HyperRT further preserves the geometric interaction history of each MPC at the path level.

In deterministic channel modeling, each MPC is generated through a sequence of geometric interactions, including reflection, diffraction, penetration, or scattering. In HyperRT, these interactions are retained in the channel outputs. During ray-based computation, each valid path maintains its propagation parameters and geometric interaction record, including the coordinates of collision points, intersected facets, and the corresponding objects encountered along the trajectory.

In this representation, the key element for propagation (multi-)path-level attribution is the geometric interaction record $\mathcal{G}_k$ associated with the $k$th path. During ray-based computation, each valid path preserves its collision point coordinates, the intersected facets, and the corresponding objects along its propagation trajectory. As a result, each MPC remains explicitly connected to the geometry and materials that contribute to its formation.

\subsection{Implications for End-to-End DT Operation}

Table~\ref{tab:output_struct} summarizes the structured channel outputs preserved in HyperRT, including the multi-dimensional propagation parameters of each MPC, its geometric interaction, and the component-level decomposition of the channel representation.

\begin{table*}[!t]
\centering
\caption{Structured channel outputs in HyperRT.}
\label{tab:output_struct}
\setlength{\tabcolsep}{4pt}
\renewcommand{\arraystretch}{1.1}
\begin{tabular}{p{3.5cm} p{4.5cm} p{2cm} p{7cm}}
\toprule
\textbf{Output Dimension} & \textbf{Physical Meaning} & \textbf{Representation in HyperRT} & \textbf{Role in DT Operation} \\
\midrule
Path amplitude & Amplitude response of each MPC & $a_k$ & Supports path strength characterization and power-related channel analysis. \\

Path phase & Phase response of each MPC & $\phi_k$ & Preserves phase information for coherent channel representation. \\

Delay & Propagation time of each MPC & $\tau_k$ & Supports temporal channel characterization and CIR construction. \\

Spatial angles & Departure and arrival angle information of each MPC & $\Omega_k$ & Supports spatial propagation characterization and beam-related analysis. \\

Polarization response & Polarization-dependent propagation behavior of each MPC & $\mathbf{P}_k$ & Supports polarization-sensitive channel modeling. \\

Geometric interaction record & Collision points, intersected facets, and corresponding objects along the path & $\mathcal{G}_k$ & Preserves geometry-linked attribution and the complete interaction history of each MPC. \\

\hline

Background channel component & Channel contributions associated with persistent static structures & $H_{\mathrm{bg}}(t,f)$ & Preserves the stable contribution of buildings, terrain, and infrastructure. \\

Dynamic channel component & Channel contributions involving dynamic objects and mixed interaction chains & $H_{\mathrm{dyn}}(t,f)$ & Captures time-varying channel contributions under propagation environment change. \\

Component-level decomposition & Separation between static and dynamic channel contributions & $H_{\mathrm{bg}}(t,f)$ and $H_{\mathrm{dyn}}(t,f)$ & Supports structured channel updating under propagation environment change. \\
\bottomrule
\end{tabular}
\end{table*}

With this design, the output layer remains aligned with the propagation environment while preserving the multi-dimensional propagation description of each MPC. This consistency supports site-specific performance analysis, object-level sensing and interpretation, root cause analysis of coverage degradation, and cross-band consistency verification.
In this sense, HyperRT is end-to-end because data acquisition, propagation environment representation, propagation computation, and channel outputs remain connected within a unified structural framework.

\section{Representative Application Case Studies}
\label{sec:case}

The following case studies illustrate application-driven instantiations of HyperRT, in which the four maintained components are combined based on available measurements, scenario requirements, and target DT functions. Different cases therefore emphasize different capabilities of HyperRT: fast trajectory-dependent channel updating, object-linked channel interpretation, or field-to-twin reproduction from UE-side measurements. More details can be found at https://www.wista.global/hyperrt/solution.

\subsection{Case Study A: 5G Railway Communications and High-Mobility DTs}

\begin{figure}[!t]
\centering
\includegraphics[width=1\columnwidth]{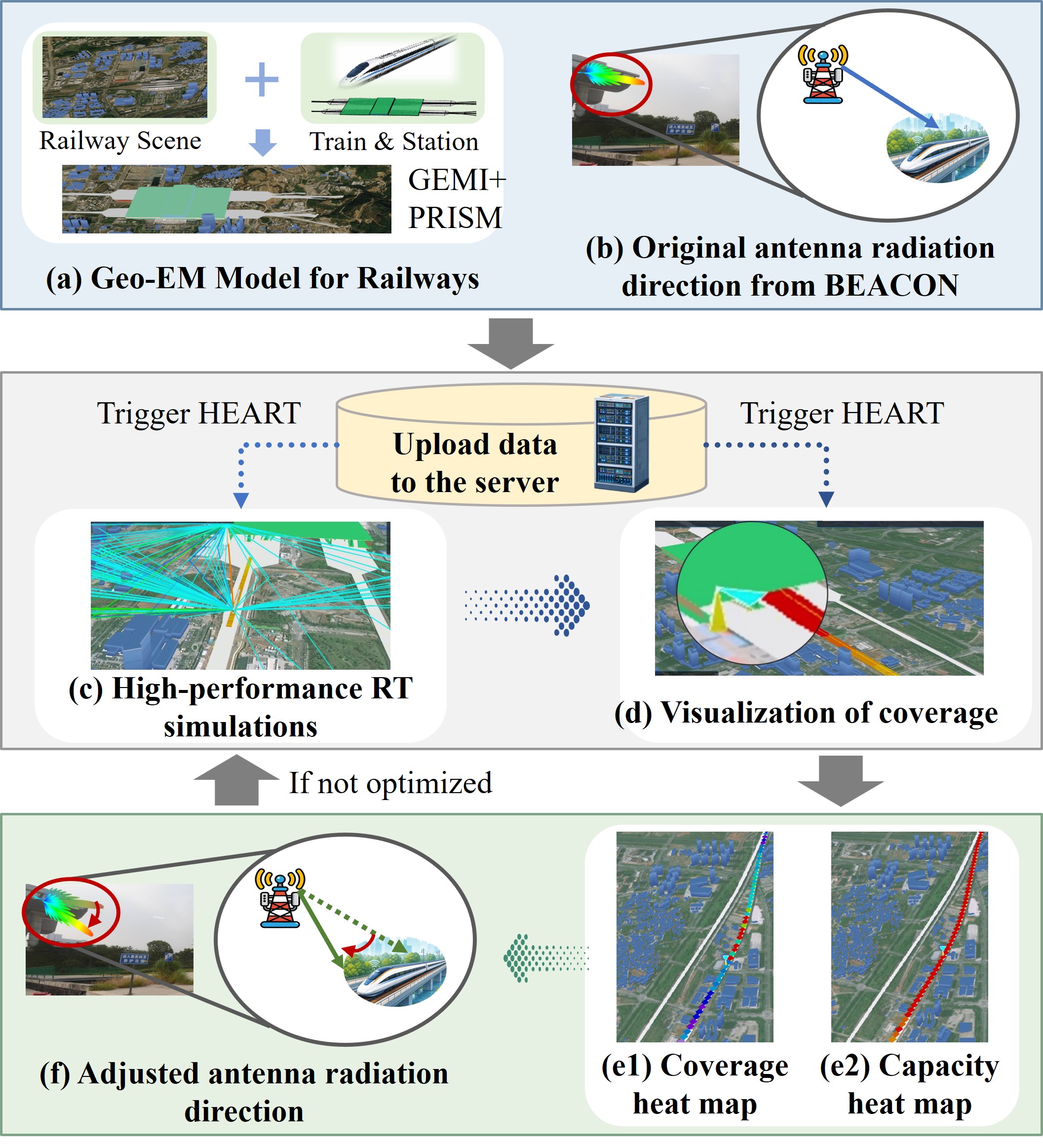}
\caption{Representative 5G-R RCDT outputs and evaluation views: trajectory-aware CIR generation, coverage optimization, and postprocessing of beam adjustment results.}
\label{fig:case_5gr}
\end{figure}

Railway communication scenarios combine two distinctive characteristics: a highly structured infrastructure and rapidly varying propagation conditions along the train's trajectory. Track geometry, stations, and surrounding facilities create a geometry layout that is highly regular at the macroscopic level, while train motion continuously changes propagation distance, visibility, Doppler behavior, and beam alignment conditions. As a result, railway communications require a DT workflow that supports rapid channel updates under high mobility. This case study shows how HyperRT supports such a workflow for 5G for railway communications (5G-R). Fig.~\ref{fig:case_5gr} presents representative 5G-R RCDT outputs and evaluation views, including CIR generation, coverage optimization, and postprocessing of beam adjustment results.

\paragraph{Inputs} The inputs include three parts.
(i) A Geo-EM model of the target railway area is reconstructed through GEMI, including terrain, buildings, tracks, stations, and the surrounding propagation environment.
(ii) BS and emitter location sets are needed, as well as frequency, bandwidth, antenna patterns, etc.
(iii) Channel measurement data along the train's trajectory (e.g., CIR, RSRP), along with meteorological conditions (e.g., temperature, humidity, pressure), to support material EM property retrieval and model validation.

\paragraph{Processing Pipeline}
As shown in \figurename~\ref{fig:case_5gr}, GEMI reconstructs a Geo-EM model for the railway scenario. To balance fidelity and efficiency, higher geometric resolution is maintained near tracks and stations, while coarser representation is used in distant regions during train motion and continuously evaluates interactions. These are then integrated into the city-scale propagation environment to preserve the main operational structures of the railway system. Based on the Geo-EM model, PRISM incorporates antenna radiation information, channel measurements, and meteorological data to retrieve the material EM properties required for deterministic channel modeling. HEART then performs highly efficient channel generation along the train path. Through correlated snapshot processing, incremental updating, and caching, the system maintains efficient channel refreshing under train motion and continuously evaluates the interaction between fixed infrastructure and moving trains.

\paragraph{Outputs} 
The outputs include time-stamped CIRs along the train trajectory that describe time-varying railway communication scenarios, as well as coverage and capacity maps for beam management analysis and network configuration refinement.

\paragraph{Performance Evaluation}

The evaluation focuses on channel reproduction accuracy and updating efficiency. In terms of accuracy, the reproduced railway communication channel agrees well with field measurements, with the RMSE between predicted and measured RSRP remaining below {6 dB}. In terms of efficiency, correlated-snapshot RT substantially reduces the cost of iterative updating compared with snapshot-independent processing. Representative deployments show that, under the same Geo-EM model, each snapshot can be completed within 500 ms, corresponding to about a 94\% reduction in per-iteration simulation time \cite{GuanHyperRT2026}. At the system level, railway coverage and capacity results can be refreshed within tens of seconds. These results indicate that HyperRT supports reliable site-specific prediction and fast, iterative updating for railway network planning and optimization.

\subsection{Case Study B: Urban ISAC in Low-Altitude 3D Spaces}

Compared with the railway case, where the main challenge is driven by high-speed motion along a constrained trajectory, the present case is distinguished by the increased degrees of freedom of moving scatterers \cite{newref33}.
To be more specific, urban low-altitude ISAC scenarios combine dense static infrastructure with highly dynamic targets distributed across roads and near airspace \cite{new_6}. Buildings, roadside vegetation, and intermittent vehicular traffic create strong reflection, blockage, and scattering effects, while UAVs introduce additional mobility and height variation. Under these conditions, communication and sensing depend on a propagation model that preserves both channel fidelity and the physical origin of dominant echoes. This case demonstrates how HyperRT supports this workflow for ISAC operations in urban low-altitude environments.

\paragraph{Inputs} The inputs include three parts.
(i) A geo-registered urban area, along with the location and size of the target area. 
(ii) Dynamic object trajectories, including vehicle motion along road lanes and UAV flight paths within a 3D air corridor. 
(iii) System and link-level parameters are specified, including carrier frequency, bandwidth, and the basic communication configuration required for ISAC evaluation.

\paragraph{Processing Pipeline}
HyperRT first initiates the acquisition and reconstruction of propagation data over the specified area. A UAV platform collects multi-modal measurements across the target region. The GEMI then converts the reconstructed geometry into a propagation-ready Geo-EM map with material segmentation. 
Subsequently, material EM properties are retrieved through physics-constrained calibration using collected channel observations and environmental metadata.
Static infrastructure (e.g., buildings and vegetation) and dynamic objects (e.g., vehicles and UAVs) are integrated into a unified description. 
HEART subsequently performs highly efficient RT computation for each MPC associated with its physical interaction source (e.g., a building façade, a moving vehicle body, or a UAV structure), thereby enabling object-aware channel decomposition.

\begin{figure}[!t]
\centering
\includegraphics[width=1\columnwidth]{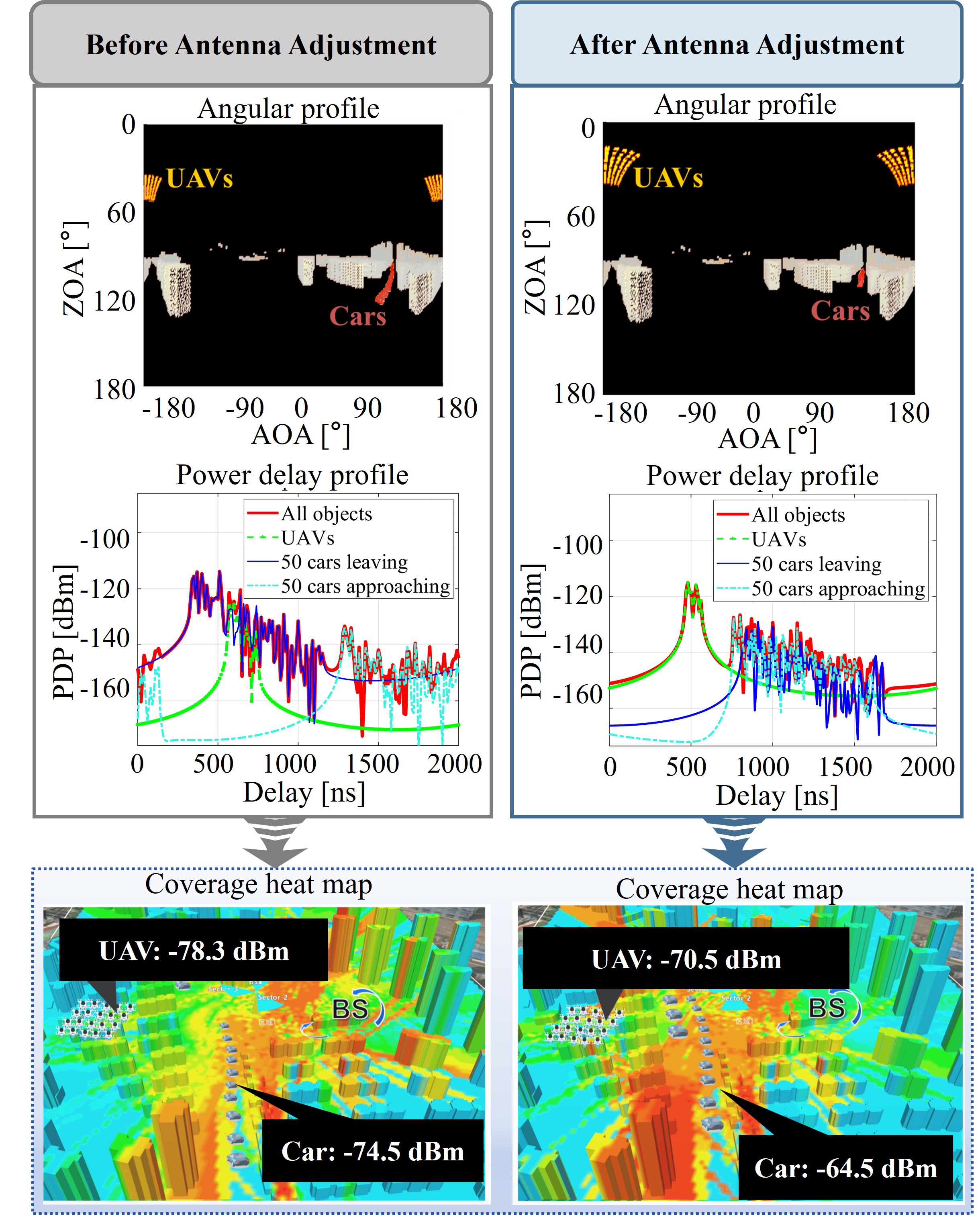}
\caption{Object-aware ISAC/channel decomposition illustration (example visualization adapted from \cite{65})}
\label{fig:case_isac_object}
\end{figure}

\paragraph{Outputs}
Fig.~\ref{fig:case_isac_object} presents two types of outputs for this case study:
(i) Object-labeled MPC sets, including delay, angle, and Doppler signatures linked to identifiable physical objects. 
(ii) Angular profiles and power delay profiles are obtained for dynamic beam adaptation guidance.
These outputs enable sensing decisions and beam-steering strategies to be executed in a geometry-consistent, continuously refreshed DT.

\paragraph{Performance Evaluation} 
The evaluation focuses on calibrated channel reproduction and object-oriented optimization performance. In terms of reproduction accuracy, the RMSE between calibrated received power and field measurements is 3.22 dB, indicating that HyperRT reproduces the urban low-altitude ISAC scenario with some fidelity after calibration. In terms of operational gain, using HyperRT results to guide beam or antenna steering improves the received power of key targets, including vehicles and UAVs, by 8--12 dB. These results indicate that HyperRT supports effective object-oriented optimization in dynamic urban low-altitude scenarios.

\subsection{Case Study C: Field-to-Twin Reproduction for UE Algorithm Optimization}

The previous two case studies mainly focus on specific links or localized dynamic scenarios, whereas this case further extends to field-to-twin reproduction over a much larger scope. The target of interest expands from single links to UE testing and cell-level optimization.
In an urban roadside deployment scenario, intermittent throughput degradation was observed along a specific road segment during peak hours.
To analyze and optimize UE-side algorithms under such conditions, the measured propagation environment must be reconstructed in a controllable manner. This case study shows how HyperRT supports end-to-end field-to-twin reproduction.

\paragraph{Inputs}
The inputs include three parts.
(i) Drive-test measurements collected by a commercial UE, including longitude and latitude, TA, RSRP, and subcarrier spacing (SCS). 
(ii) A Geo-EM model of the target area, together with meteorological data provided by GEMI.
(iii) 3D antenna radiation patterns, BS candidate sets, and locations of the target area. The detailed setting can be found in Table~\ref{tab:ue_repro_config}.

\begin{table}[!t]
\centering
\caption{Simulation configuration of the case study.}
\label{tab:ue_repro_config}
\begin{tabular}{>{\centering\arraybackslash}m{3.8cm} >{\centering\arraybackslash}m{3.6cm}}
\toprule
\textbf{Parameter} & \textbf{Setting} \\
\midrule
Center frequency 
& 2\,565 MHz \\
Bandwidth 
& 100 MHz \\
Frequency samples 
& 819 \\
BS and emitter antenna type 
& Directional antenna \\
RX antenna type 
& Omnidirectional antenna \\
Model size 
& 1.3~km $\times$ 1.7~km \\
Mesh complexity 
& 5\,600 triangular facets \\
\parbox[c][2.6\baselineskip][c]{3.8cm}{\centering Propagation mechanisms}
&
\parbox[c][2.6\baselineskip][c]{3.6cm}{\centering Direct path, transmission, 1st-order reflection, scattering} \\
\bottomrule
\end{tabular}
\end{table}

\paragraph{Processing Pipeline}

\begin{figure}[!t]
\centering
\includegraphics[width=\columnwidth]{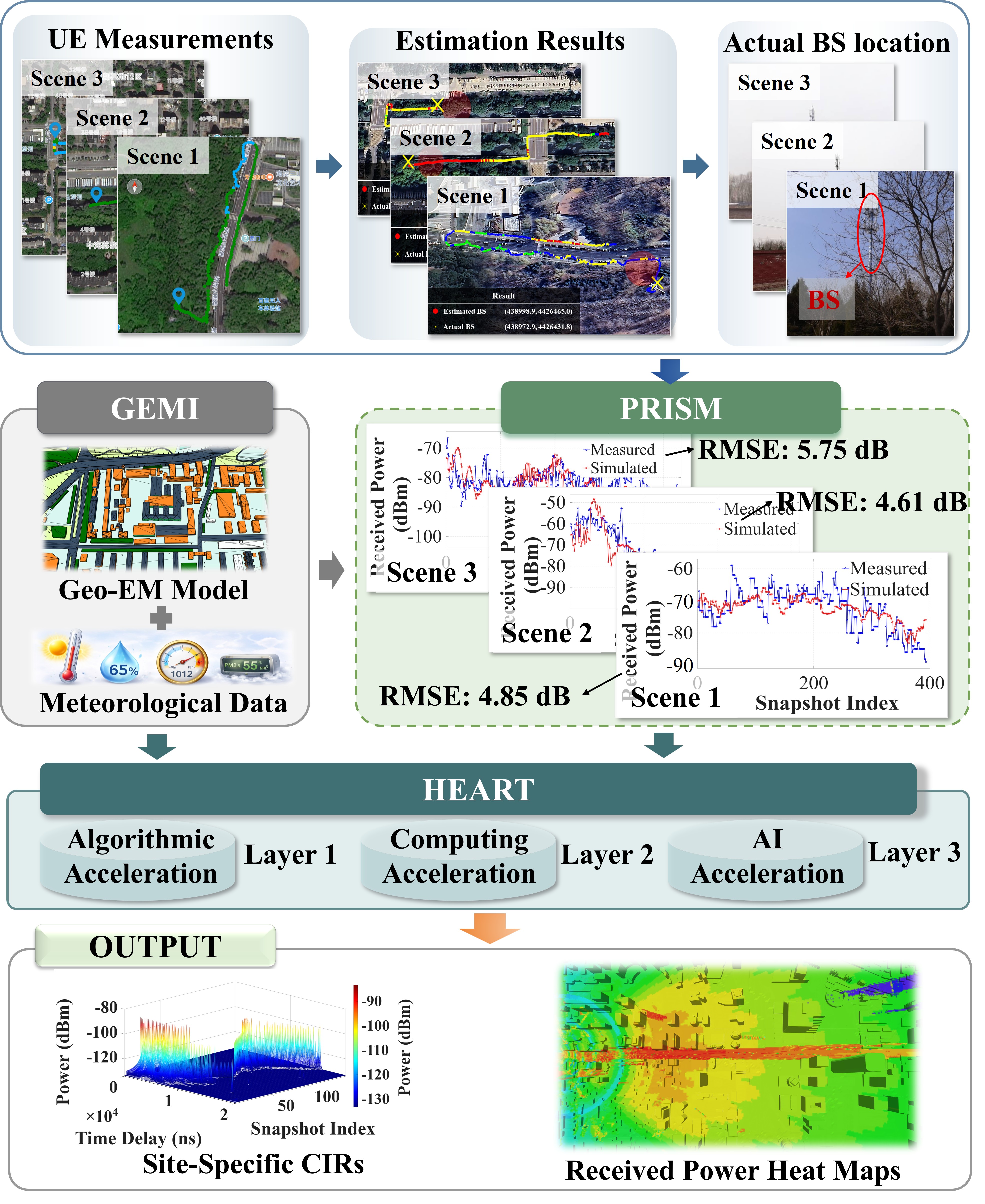}
\caption{Field-to-twin reproduction workflow and representative outputs: across three urban roadside scenarios, UE measurements are used to infer BS and emitter locations, and generate site-specific CIRs and received power heatmaps.}
\label{fig:case_terminal_result}
\end{figure}

The workflow begins with reconstructing the propagation environment, as shown in Fig.~\ref{fig:case_terminal_result}. GEMI first organizes measured propagation data to generate the Geo-EM model, along with material segmentation and meteorological data. Based on these inputs, PRISM combines the reconstructed geometry, meteorological observations, and UE-side measurements to retrieve the material EM properties under physical constraints. On this basis, BEACON matches the UE measurements to candidate BS and emitter locations in the surrounding area and determines the serving BS and emitter for subsequent propagation reproduction. These results are then delivered to HEART for site-specific channel generation, which obtains CIRs and received power distributions at the target locations.

\paragraph{Outputs}

The outputs include a field-consistent DT of the target area, site-specific CIRs, and received-power heat maps for the configured waveform and bandwidth. These results can be used directly for UE-side algorithm evaluation, parameter tuning, and resource adaptation analysis in controllable, repeatable DT.

\paragraph{Performance Evaluation}

\begin{table}[!t]
\centering
\caption{Performance evaluation results for the case study across three deployment scenes.}
\label{tab:ue_repro_results}
\setlength{\tabcolsep}{2pt}
\renewcommand{\arraystretch}{1}
\resizebox{\columnwidth}{!}{%
\begin{tabular}{c c c c c c c}
\toprule
\headcellbox{1.1cm}{\textbf{Scene}}
&
\headcellbox{1.1cm}{\textbf{Snapshots}}
&
\headcellbox{1.8cm}{\textbf{BS/emitter}\par \textbf{localization error}}
&
\headcellbox{1.1cm}{\textbf{RSRP}\par \textbf{RMSE}}
&
\headcellbox{1.3cm}{\textbf{BEACON}\par \textbf{runtime}}
&
\headcellbox{1.3cm}{\textbf{PRISM}\par \textbf{runtime}}
&
\headcellbox{1.3cm}{\textbf{Total}\par \textbf{runtime}} \\
\midrule
Scene 1 & 709 & 52 m & 4.85 dB & 9 s  & 3.71 s & 12.71 s \\
Scene 2 & 432 & 20 m & 4.61 dB & 7 s  & 4.33 s & 11.33 s \\
Scene 3 & 305 & 39 m & 5.75 dB & 16 s & 4.05 s & 20.05 s \\
\bottomrule
\end{tabular}%
}
\end{table}

The serving-BS selection results, spatial deviation, and runtime are summarized in Table~\ref{tab:ue_repro_results}. The BS and emitter localization errors range from 20 m to 52 m, and the RMSE of RSRP ranges from 4.61 dB to 5.75 dB. It is noted that all three scenes simulate 819 frequency points, with 709, 432, and 305 snapshots in Scenes 1, 2, and 3, respectively. The reported sum-up runtime includes both the BEACON and PRISM stages, ranging from 11.33 s to 20.05 s; specifically, the BEACON runtime is 9 s, 7 s, and 16 s, and the PRISM runtime is 3.71 s, 4.33 s, and 4.05 s, respectively. These results show that HyperRT supports efficient field-to-twin reproduction while maintaining reliable site-specific consistency for UE-side testing.

\begin{table*}[!t]
\centering
\caption{Representative HyperRT case studies summarized by scenario characteristics, core capabilities, delivered functions, and representative results.}
\label{tab:case_summary}
\setlength{\tabcolsep}{4pt}
\renewcommand{\arraystretch}{1.1}
\begin{tabular}{p{2.1cm} p{3.7cm} p{3.7cm} p{3.7cm} p{3.8cm}}
\toprule
\textbf{Case Study} 
& \textbf{Scenario Characteristic} 
& \textbf{Core HyperRT Capability} 
& \textbf{Delivered Function} 
& \textbf{Representative Result} \\
\midrule
A: Railway 5G-R 
& High-speed motion along a constrained trajectory, rapid visibility variation, and frequent beam adjustment demand 
& Fast trajectory-dependent channel updating in structured railway scenarios 
& Coverage and capacity updating, together with beam management support along the train trajectory 
& RMSE of RSRP below 6 dB, with about 94\% reduction in per iteration simulation time \\

B: Urban ISAC 
& Increased degrees of freedom of moving scatterers in low-altitude 3D urban space 
& Calibrated object linked multipath decomposition with propagation environment consistent propagation reproduction 
& Beam or antenna steering guidance for vehicles and UAVs 
& Calibrated received power RMSE of 3.22 dB, with 8--12 dB received power improvement for key targets \\

C: Field-to-twin reproduction 
& Large-scale roadside or corridor-level scenario with uncertain serving infrastructure 
& End-to-end field-to-twin reconstruction from UE measurements
& UE side algorithm evaluation, parameter tuning, and resource adaptation in controllable DT 
& BS and emitter localization error of 20--52 m, RMSE of RSRP of 4.61--5.75 dB, and runtime of 3.71--4.33 s \\
\bottomrule
\end{tabular}
\end{table*}
Table~\ref{tab:case_summary} summarizes the three representative HyperRT case studies from four perspectives: scenario characteristics, core capability, delivered function, and representative result. The comparison shows that the three cases cover complementary operational regimes. Case A focuses on high-mobility railway communication, where the main requirement is fast, trajectory-dependent updates in the face of rapid variations in propagation. Case B addresses urban low-altitude ISAC, where the main challenge comes from the increased degrees of freedom of moving scatterers and the need for object-linked propagation interpretation. Case C further extends the scope to field-to-twin reproduction in larger roadside- or corridor-level scenarios, where the serving infrastructure must be identified to enable controllable UE-side testing. Taken together, these cases demonstrate that the operational value of HyperRT lies in its ability to update components of the RCDT workflow based on scenario-specific uncertainty sources and refresh requirements across diverse implementations.

\section{Open Challenges and Future Research Directions}
\label{sec:openchallenges}

\begin{figure*}[!t]
\centering
\includegraphics[width=1.93\columnwidth]{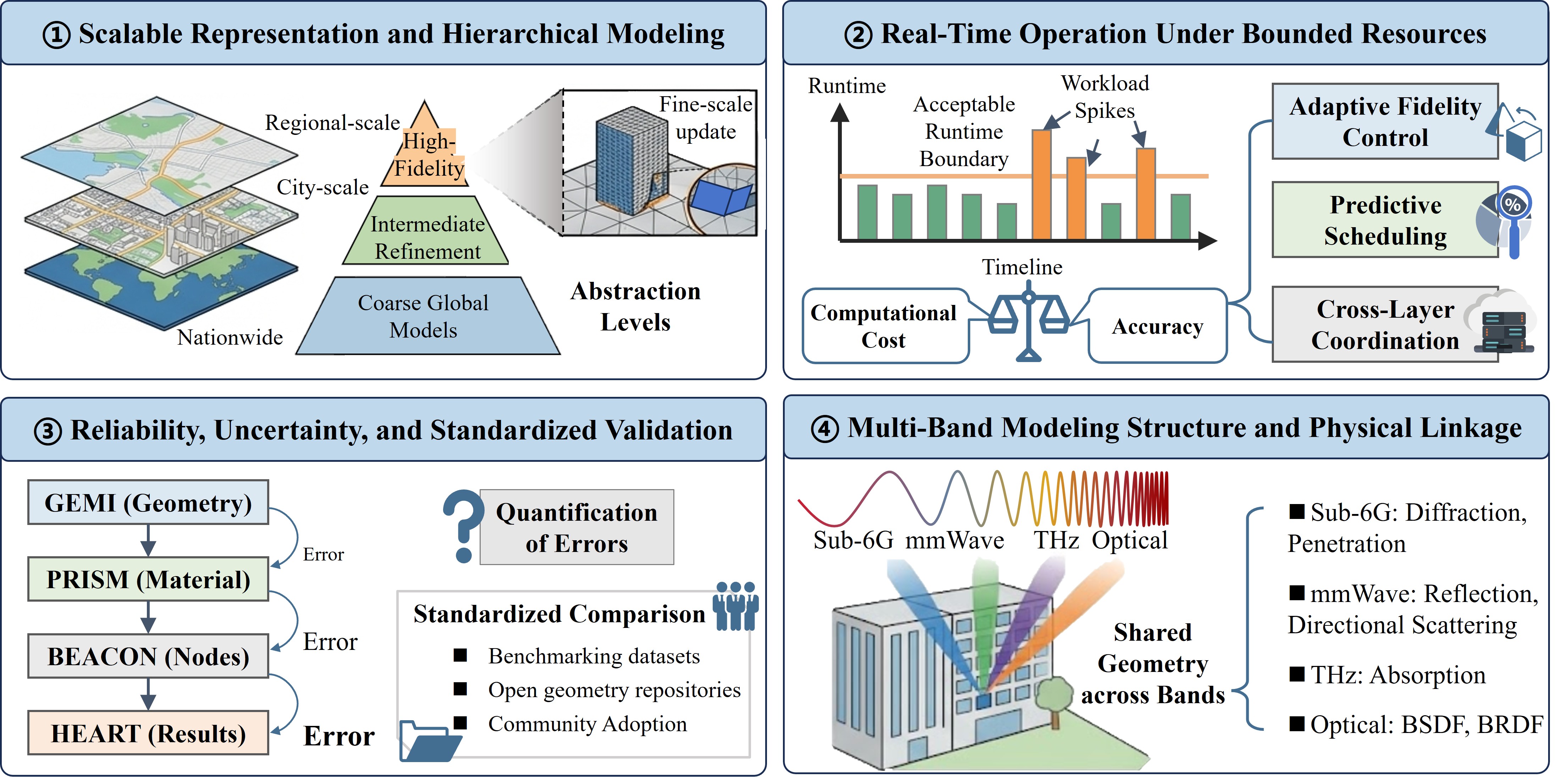}
\caption{Core open challenges in operational RCDT.}
\label{fig:challenge}
\end{figure*}

HyperRT establishes a unified workflow for RCDTs, covering automated Geo-EM model reconstruction, measurement-aligned retrieval of material EM properties, BS and emitter configuration inference, efficient-fidelity propagation computation, and structured channel outputs. These components, together, form a practical foundation for site-specific, continuously updated DT operation. At the same time, several open challenges, as shown in Fig.~\ref{fig:challenge}, remain before such systems can be extended from the regional scales to wide-area, long-term, and operationally autonomous deployments.

\subsection{Core Open Challenges}

\paragraph{Scalable Representation and Hierarchical Modeling}

While HyperRT enables regional-scale RCDTs, scaling toward city-scale and even nationwide deployment remains fundamentally a representation challenge, with computational efficiency being only one part of the problem.
City-scale propagation environments require hierarchical, multi-resolution modeling, in which coarse geometric and material abstractions provide global coverage and high-fidelity Geo-EM refinement is selectively activated in regions of interest. 
The key difficulty lies in maintaining structural consistency across abstraction levels, so that fine-scale updates do not contradict coarse-scale models.

Therefore, future research may lie in addressing representation hierarchies that preserve object consistency and material coherence while enabling scalable storage, indexing, and update management across wide-area deployments.

\paragraph{Real-Time Operation Under Bounded Resources}

Real-time DT operation requires predictable performance under constrained computational budgets. 
Although triple-layer efficiency optimization substantially reduces runtime, guaranteeing update cadence in highly dynamic scenarios remains challenging. 
Adaptive fidelity control, predictive scheduling, and cross-layer coordination between DTs and operational networks are required to balance accuracy and computational cost. 
Unlike offline simulation, operational RCDTs must provide acceptable computational runtime even under workload spikes, 
which motivates deeper integration between propagation engines and distributed computing infrastructure.

\paragraph{Reliability, Uncertainty, and Standardized Validation}

As RCDTs become embedded in network planning, maintenance, and optimization loops, their outputs must be accurate and
trustworthy.
Uncertainty quantification across geometry reconstruction, material EM property retrieval, and propagation computation efficiency remains an open research direction. 
In this case, principled confidence estimation and uncertainty-aware refresh policies are necessary to prevent degradation of RCDT fidelity.

This lead to another consideration, that is, the multipule modules (GEMI, PRISM, BEACON, and HEART) introduces a critical open challenge: the quantitative analysis and mitigation of error propagation. Early-stage inaccuracies, such as geometric distortions from coarse 3D mesh simplifications in GEMI, can cascade and non-linearly amplify throughout the pipeline. These accumulated uncertainties pose a significant threat to the fidelity of the final channel generation, particularly for high-frequency bands (mmWave and sub-THz) where millimeter-level precision is often required for spatial multiplexing and beam tracking.

Future research must prioritize establishing rigorous mathematical frameworks to quantify uncertainty bounds and trace error trajectories across the entire DT pipeline.
Standardized benchmarking datasets, open geometry repositories, and reproducible evaluation methodologies 
They are essential for fair comparison and community-wide adoption.

\paragraph{Multi-Band Modeling Structure and Physical Linkage}

Future wireless systems span the sub-6 GHz, mmWave, THz, and optical regimes. 
These bands are governed by distinct dominant mechanisms, ranging from diffraction and penetration to reflection, absorption, and radiative scattering.
Therefore, multi-band DTs are better understood as supporting shared structural foundations across frequencies, while allowing band-specific parameterization. 
Instead, the challenge lies in organizing band-specific physical models under a shared geometric representation while preserving physically meaningful linkages between them.

The geometry of the propagation environment is common across bands, but the propagation-mechanism models (e.g., Fresnel reflection, scattering, BRDF) must be selected and parameterized based on frequency-dependent physics. 
Material EM properties, therefore, require dispersion-aware parameterizations that allow each band to invoke its own propagation mechanism model 
without creating incompatible or ad-hoc parameter sets.
A key open research direction is the development of scalable frameworks that manage this “shared-geometry, band-specific-physics” structure, ensuring that cross-band modeling remains physically interpretable and structurally unified across bands.

\subsection{Long-Term Goal: Toward Self-Evolving RCDTs}

A long-term goal is to build RCDTs that autonomously detect inconsistency between predicted and measured RC characteristics, identify which component of the maintained RCDT has become unreliable, and trigger only the necessary update. This requires not only better sensing integration but also reliable uncertainty estimation across geometry maintenance, EM-property retrieval, node calibration, and AI-assisted channel generation.

\paragraph{Site-Specific Channel Data Generation for AI Training}

One near-term value of operational RCDTs is the generation of site-specific channel data for AI training. The key challenge lies in maintaining consistency among generated channels, maintained geometry, material states, and node configurations under large data volumes. Future work should therefore focus on controllable data-generation pipelines with explicit links to the RCDT state and field validation.

\paragraph{Edge-Enabled Real-Time Channel Engines}

Another promising direction is to move part of the channel-update pipeline closer to the network edge. In this setting, the main research question is how to partition the pipeline across edge devices while preserving acceptable runtime and fidelity. This calls for careful partitioning between cloud-side model maintenance and edge-side channel refresh.

\paragraph{Generative Assistance for Geo-EM Model Reconstruction}

Generative models may help fill missing observations and accelerate Geo-EM model reconstruction in GEMI. Even so, for RCDTs, their role should remain assistive, with the generated geometry retaining the surfaces, edges, and semantic boundaries that materially affect RT. A key challenge is therefore to combine generative completion with structural constraints suitable for propagation simulation.

\paragraph{AI-Driven Radio Testing in RCDT}

RCDTs also provide a controlled method for evaluating and validating AI-driven radio algorithms before deployment in operational networks. 
Within RCDT, AI-based radio control policies can be evaluated across a wide range of propagation environments, enabling city-scale experimentation without affecting real network operations. 
This capability is particularly important for safety-critical applications and infrastructure networks where reliability constraints are stringent. 
Future research is needed to develop trustworthy validation frameworks that ensure consistency between RCDTs and real-world network performance.

\section{Conclusion}
\label{sec:conclusion}

This tutorial identified the main technical gaps that prevent conventional RT frameworks from directly serving as operational RCDTs: Geo-EM model maintenance, material EM properties retrieval, operational node configuration uncertainty, and efficient-fidelity channel updating. To address these challenges, the tutorial presented HyperRT as an end-to-end framework for RCDTs, in which GEMI, PRISM, BEACON, and HEART play complementary roles to maintain a usable, refreshable workflow. Through its discussion of architectural components and enabling techniques, this tutorial has highlighted how channel modeling is evolving from offline simulation to continuously maintained RC representations.

Looking forward, the current maturity of these components remains uneven. Specifically, RT acceleration and site-specific channel generation techniques are comparatively mature, whereas long-term Geo-EM model maintenance, measurement-driven retrieval of material EM properties, robust operational node configuration correction, and fully closed-loop refresh remain open problems. Future progress will therefore rely on measurable, maintainable, and application-driven coordination across these components. In this sense, the significance of HyperRT lies in its potential to provide a maintainable channel foundation for 6G and beyond, where AI-native radio systems, ISAC, cross-band operation, and increasingly dynamic network environments call for RC representations that remain physically grounded and continuously updated. From this perspective, HyperRT is relevant not only as an RT-based channel framework but also as a candidate architectural foundation for continuously updated RC intelligence in future wireless systems.

\bibliographystyle{IEEEtran}
\bibliography{references}

\end{document}